\documentclass[lettersize,journal]{IEEEtran}
\usepackage{amsmath,amsfonts}
\usepackage{pifont}
\usepackage{algorithm}
\usepackage{array}
\usepackage[caption=false,font=normalsize,labelfont=sf,textfont=sf]{subfig}
\usepackage{textcomp}
\usepackage{stfloats}
\usepackage{url}
\usepackage{tabularx}
\usepackage{verbatim}
\usepackage{graphicx}
\usepackage{cite}
\usepackage{mathtools}
\usepackage[table]{xcolor}
\usepackage{multirow}
\usepackage{amssymb}
\usepackage{algpseudocode}
\usepackage{arydshln}
\usepackage{makecell}

\usepackage{booktabs}
\usepackage[most]{tcolorbox}

\usepackage[hidelinks]{hyperref}

\usepackage{worldflags}
\newcommand{\flg}[1]{\worldflag[length=3.5mm, width=2.3mm]{#1}}
\newcommand{\codeflag}[2]{\makebox[1.4em][l]{#1}\flg{#2}}
\newcommand{\surl}[1]{\href{https://#1}{\nolinkurl{#1}}}
\definecolor{myblue}{rgb}{0.933, 0.933, 0.996}
\definecolor{myred}{rgb}{0.996, 0.925, 0.925} 
\definecolor{mygray}{rgb}{0.914, 0.914, 0.914}
\definecolor{mypurple}{rgb}{0.945, 0.925, 0.976}
\definecolor{myheader}{RGB}{70,80,160}
\definecolor{boxgreen}{RGB}{22,115,82}
\colorlet{mygreen}{boxgreen!6}

\newcommand{\cmark}{\textcolor{green!45!black}{\ding{51}}}
\newcommand{\xmark}{\textcolor{red!65!black}{\ding{55}}}

\newcommand{\diff}[1]{%
  \mbox{\normalsize\ifcase#1\or$\bigstar$\or$\bigstar\bigstar$%
  \or$\bigstar\bigstar\bigstar$\or$\bigstar\bigstar\bigstar\bigstar$\fi}}

\makeatletter
\renewcommand\Huge{\@setfontsize\Huge{24}{28pt}}
\makeatother

\begin{document}
\bstctlcite{IEEEexample:BSTcontrol}

\title{Disentangled Deepfake Source Verification: Unified Formulation and Hyperbolic Embedding Framework}


\author{Xi~Xuan$^{\dagger}$, Tomi~H.~Kinnunen%
\thanks{This work was supported by Finnish AI-DOC project
``Explainable Speech Deepfake Characterization'' (Decision No.
VN/3137/2024-OKM-6) and Research Council of Finland project
``SPEECHFAKES'' (Decision No. 349605).}
\thanks{$\dagger$: Corresponding author (Xi Xuan).}%
\thanks{Xi Xuan and Tomi H. Kinnunen are with the School of Computing, University of Eastern Finland (email: xi.xuan@uef.fi; tomi.kinnunen@uef.fi).}%

}

\markboth{Manuscript submitted to the IEEE Transactions on Audio, Speech, and Language Processing}%
{Shell \MakeLowercase{\textit{et al.}}: A Sample Article Using IEEEtran.cls for IEEE Journals}

\maketitle

\begin{abstract}

Speech deepfake source verification aims to determine whether two synthetic utterances share the same source generator. Existing systems assume that learned source embeddings are independent of speaker and language, but this assumption remains unverified. Our pilot cross-task probing experiments indicate that source embeddings retain substantial speaker and language information, suggesting entanglement between source and nuisance factors. To mitigate this, we formulate unified disentangled speech deepfake source verification, defining the task and the properties of an ideal disentangled system. We further propose a modular hyperbolic embedding framework with two novel objective functions. The first, Riemannian additive-margin softmax (RAM), maps source embeddings and class prototypes into hyperbolic space, whose negative curvature efficiently represents source-generator hierarchies in finite volume, and imposes an additive geodesic distance margin to learn more discriminative source features. The second, curriculum-disentangled RAM (CurDis-RAM), additionally integrates sample-level cosine orthogonality, batch-level cross-correlation regularization, and a progressive curriculum strategy to suppress nuisance dependencies while balancing and preserving source discriminability. Experiments on the SpoofCeleb and MLAAD datasets, using eight proposed protocols for source--speaker and source--language disentanglement, demonstrate the framework's effectiveness. The code and evaluation protocols are publicly available.\footnote{\label{fn:code}\url{https://github.com/xuanxixi/Disentangled-Source-Verification}}

\end{abstract}

\section{Introduction}

\IEEEPARstart{S}{peech} deepfake generation has progressed rapidly in recent years~\cite{survey,xuan2025wavesp}, narrowing the perceptual gap between synthetic and bonafide speech to the point that the difference is barely detectable either by humans or automatic systems~\cite{mai2023warning,xuan2025fakemamba}. This raises concerns about misuse and underscores the need to develop effective countermeasures. Although
\emph{detection} of speech deepfakes has been widely studied in
benchmarks such as the ASVspoof challenges~\cite{wang2026asvspoof},
identifying the speech generator, known as \emph{source tracing},
is an equally important but more rarely addressed task. Whereas some studies~\cite{klein24_interspeech,xuan25_spsc} address source tracing as a closed-set identification task (i.e., with a pre-defined set of speech generators), research focus has recently shifted to a verification formulation (i.e., same-vs-different generator discrimination between pairs of recordings)~\cite{negroni25_interspeech,xuan2026dis} that can naturally accommodate both known and unknown generators.

\begin{figure}[t]
    \centering
    \includegraphics[width=0.95\columnwidth]{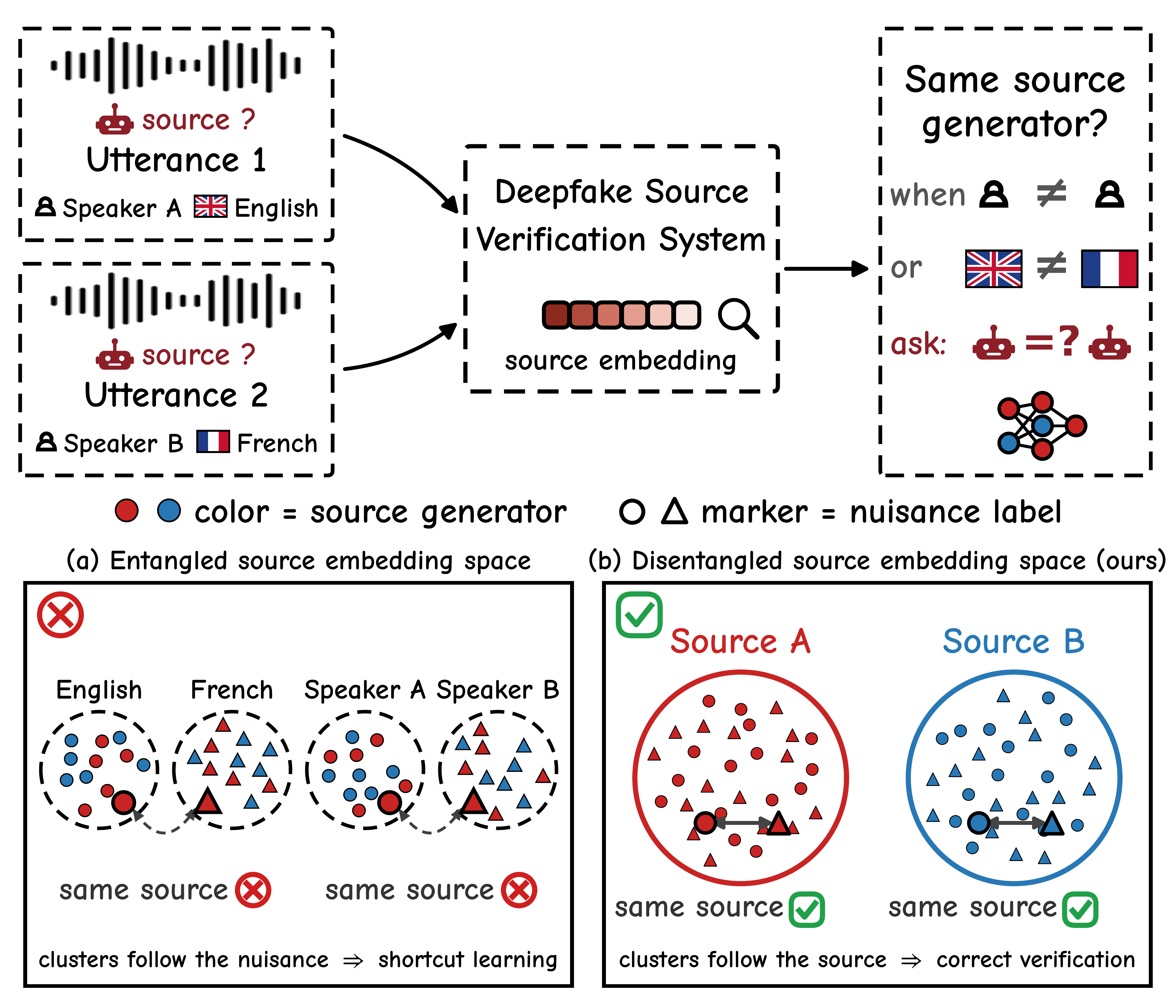}
    \vspace{-0.3cm}
    \caption{Illustration of the speech deepfake source verification system (top) and nuisance factor entanglement problem (bottom). (a) Entangled space clusters by nuisance factor, separating same-source utterances. (b) Disentangled space clusters by source generator, enabling correct verification.}
\label{fig:problem_entanglement}
    \vspace{-0.7cm}
\end{figure}

Synthetic speech waveforms encode both low-level synthesis artifacts and 
high-level linguistic and paralinguistic cues such as content, prosody, timbre, speaker, and language, which can be entangled with synthesis
artifacts in complex ways~\cite{baade24_interspeech,kassiotis2025disentangling}. In our work, we refer to speech factors that vary independently of the source generator, specifically speaker and language, as \emph{nuisance factors} (Section~\ref{sec:problem} formalizes this notion). Although knowledge of the speaker or the language may aid closed-set source tracing (e.g., when a commercial TTS system provides stock voices that differ from those used by other systems), we aim to develop models that rely on synthesis artifacts rather than speaker or language ``shortcuts''~\cite{geirhos2020shortcut}. As illustrated in Fig.~\ref{fig:problem_entanglement}, an ideal source tracing model should \emph{ignore} speaker- or language-related traits and focus on detecting generalizable source traits regardless of speakers or languages. However, the influence of these nuisance factors on source verification remains largely unexplored; in Section~\ref{sec:related}, we review the limited prior work. Disentangling nuisance factors and processing artifacts therefore remains an open question and calls for systematic investigation.

We aim first to formulate disentangled deepfake source verification, instantiate it with a novel unified framework, and evaluate it using carefully constructed protocols. In the early stages of our study, we conducted \emph{cross-task} pilot evaluations following the methodology of~\cite{raj2019probing} to assess whether source embeddings are independent of nuisance factors. The key assumption in probing is that any property encoded in the embedding can be predicted, with classifier performance proportional to the encoded information~\cite{dehak2010front}. Hence, a model designed for source verification should not succeed in language or speaker verification, and vice versa. However, the probing results in Table~\ref{tab:pilot} indicate that embeddings learned for one task retain substantial information about the other, revealing non-negligible entanglement between nuisance and source traits. \textbf{This motivated us to develop a more elaborate embedding-optimization approach that reduces reliance on nuisance cues and improves robustness when speaker identity or language is non-discriminative.}

\begin{table}[t]
\centering
\footnotesize
\setlength{\tabcolsep}{2pt}
\caption{Pilot cross-task experiments. High off-diagonal performance reveals strong entanglement between source and nuisance traits, motivating speaker and language disentanglement. Further details are in our code repository.\textsuperscript{\ref{fn:code}}}
\vspace{-0.2cm}
\label{tab:pilot}
\resizebox{\columnwidth}{!}{%
\begin{tabular}{@{}c@{\hspace{8pt}}c@{}}
\textbf{(a) SpoofCeleb} & \textbf{(b) MLAAD} \\[2pt]
\begin{tabular}{l cc cc}
\Xhline{1.2pt}
\multirow{2}{*}{\textbf{Extractor}} &
\multicolumn{2}{c}{\textbf{Task 1 (Source)}} &
\multicolumn{2}{c}{\textbf{Task 3 (Speaker)}} \\
\cline{2-3}\cline{4-5}
& EER(\%) & AUC & EER(\%) & AUC \\
\hline
Source  & \cellcolor{myblue}$1.45$ & \cellcolor{myblue}$0.9833$ & $10.28$ & $0.8955$ \\
Speaker & $22.88$ & $0.8409$ & \cellcolor{myblue}$2.19$ & \cellcolor{myblue}$0.9658$ \\
\Xhline{1.2pt}
\end{tabular}
&
\begin{tabular}{l cc cc}
\Xhline{1.2pt}
\multirow{2}{*}{\textbf{Extractor}} &
\multicolumn{2}{c}{\textbf{Task 1 (Source)}} &
\multicolumn{2}{c}{\textbf{Task 2 (Language)}} \\
\cline{2-3}\cline{4-5}
& EER(\%) & AUC & EER(\%) & AUC \\
\hline
Source   & \cellcolor{myblue}$0.94$ & \cellcolor{myblue}$0.9947$ & $18.40$ & $0.8635$ \\
Language & $19.19$ & $0.8643$ & \cellcolor{myblue}$2.86$ & \cellcolor{myblue}$0.9570$ \\
\Xhline{1.2pt}
\end{tabular}
\end{tabular}}
\vspace{-0.5cm}
\end{table}

Figure~\ref{fig:framework00} illustrates the proposed unified, factor-disentangled framework, detailed in Section~\ref{sec:method}. Unlike purely end-to-end deepfake source verification systems~\cite{klein24_interspeech,xuan25_spsc,10.1145/3746027.3761981}, our framework preserves modularity and interpretability. We use off-the-shelf, pretrained speaker and language embedding extractors as plug-and-play nuisance encoders rather than learning disentangled representations from scratch. Importantly, these encoders are required only during training, which ensures low inference-time complexity. Similar to~\cite{khan26_interspeech}, we explicitly promote disentanglement by suppressing statistical dependence between source and nuisance embeddings while preserving source discriminability. We optimize all trainable components toward a common source-verification objective in hyperbolic space, grounded in hyperbolic (or Riemannian) geometry (Section~\ref{sec:prelim}). This modeling choice reflects the hierarchy of synthesis sources, from architecture families to model versions and checkpoints~\cite{falez25_interspeech}. Unlike Euclidean space, hyperbolic space has negative curvature and a volume that grows exponentially with radius, enabling efficient representation of these hierarchies and finer separation of embeddings~\cite{bdeir2026robust}. 

Our preliminary study~\cite{xuan2026dis} disentangled only the speaker factor for speech deepfake source verification. This work substantially extends it with a general problem formulation, a unified modular hyperbolic embedding framework, novel training objectives, new evaluation protocols, and comprehensive experiments. We summarize our contributions as follows:
\begin{itemize}
\item To our knowledge, we are the first to formulate unified disentangled speech deepfake source verification (Section~\ref{sec:problem}), defining the general task and the properties of an ideal disentangled system;
\item We propose a modular hyperbolic embedding framework (Fig.~\ref{fig:framework00}) that leverages a frozen nuisance encoder to disentangle the corresponding high-level speech factor, with two novel objective functions. The first, Riemannian additive-margin softmax (RAM), imposes an additive hyperbolic distance margin to learn more discriminative source features. The second, curriculum-disentangled RAM (CurDis-RAM), further integrates dual-level disentanglement and a progressive curriculum strategy, suppressing nuisance dependencies while preserving source discriminability;
\item We design eight evaluation protocols, newly constructed on SpoofCeleb~\cite{jung2025spoofceleb} and MLAAD~\cite{muller2024mlaad}. Although both datasets are widely used, they lack standardized protocols for benchmarking disentangled source verification at varied difficulty levels. Our protocols pair seen and unseen sources with matching and differing nuisance labels. The speaker protocols span both genders, and the language protocols cover nine languages from three families;
\item We provide extensive validation of the proposed framework through main experiments and ablation, sensitivity, cross-language, and visualization analyses, going far beyond our initial study in~\cite{xuan2026dis};
\item We release code and evaluation protocols\textsuperscript{\ref{fn:code}} for researchers seeking a state-of-the-art model with reproducible protocols on widely adopted datasets, and for students or practitioners interested in a theoretically grounded and empirically validated formalization of source verification.
\end{itemize}

\vspace{-0.10cm}
\section{Related Work} 
\label{sec:related}

\subsection{Speech Deepfake Source Tracing}

Source tracing (ST) aims to identify the generator that produced a synthetic speech utterance~\cite{SourceTracing,klein24_interspeech,negroni25_interspeech,xie2025neural}. Existing ST studies address mainly three aspects: ST system design, neural codec ST, and generalization. Regarding the first,~\cite{klein24_interspeech} compared end-to-end and two-stage ST systems, and~\cite{xie24_interspeech} proposed a generalized ST framework with real emphasis and fake dispersion strategies. Regarding approaches aimed at identifying the underlying neural codec of deepfake audio, in turn, ~\cite{chen25j_interspeech} introduced a neural audio codec taxonomy, and~\cite{XIE2026134675} presented the ST-Codecfake dataset for benchmarking. Finally, regarding generalization,~\cite{doan25_interspeech} introduced a variational-information-bottleneck-based method to improve generalization to unseen acoustic conditions and vocoders. Softmax energy was introduced in~\cite{klein25_interspeech-open-set} for out-of-distribution detection of unseen synthesizers. In~\cite{xuan25_spsc}, we presented the first multilingual ST benchmark on the MLAAD corpus~\cite{muller2024mlaad} and analyzed cross-lingual generalization.

Whereas the approaches reviewed above emphasize benchmark design and generalization, recent ST studies have shifted their focus to deep metric learning with angular margins to learn source-discriminative representations. For instance,~\cite{falez25_interspeech} considered few-shot ST and scored same- and different-source trials using cosine similarity. Moreover, multi-class $N$-pair loss has been integrated with Conformer and RegMixup to improve the discrimination of synthetic sources~\cite{kulkarni25_interspeech}. Furthermore, several metric-learning loss functions, including AM-Softmax~\cite{8331118}, AAM-Softmax~\cite{deng2019arcface}, generalized end-to-end (GE2E) loss~\cite{wan2018generalized}, and angular prototypical loss~\cite{chung20b_interspeech}, were evaluated for ST in~\cite{koutsianos25_interspeech}, with AAM-Softmax achieving the highest performance.

\emph{However, these loss functions constrain models to learn source embeddings in a Euclidean space, which is not ideal for modeling hierarchical structure of synthesis source distributions: source generators divide into architecture families, which further branch into model versions and checkpoints~\cite{sheth2025curved}. As we will demonstrate, embedding source traits into a hyperbolic space instead leads to stronger discrimination. Like Euclidean space embeddings, though, the representations remain confounded with speaker and language shortcuts. The crux of our methodology,
therefore, is to combine hyperbolic source embeddings with principled nuisance disentanglement.}

\begin{table}[t]
\centering
\caption{The comparison of the proposed method with 8 existing factor-disentanglement and domain-invariant methods. SDD: speech deepfake detection (bonafide vs.\ synthetic). ST: speech deepfake source tracing (same vs.\ different synthetic source).}
\vspace{-0.2cm}
\label{tab:related_positioning}
\footnotesize
\setlength{\tabcolsep}{3pt}
\renewcommand{\arraystretch}{1.05}
\resizebox{0.88\linewidth}{!}{%
\begin{tabular}{c l c c cc c}
\toprule[1.5pt]
\multirow{2}{*}{\textbf{\#}} &
\multirow{2}{*}{\textbf{Method}} &
\multirow{2}{*}{\textbf{Year}} &
\multirow{2}{*}{\textbf{Task}} &
\multicolumn{2}{c}{\textbf{Disentangled Factor}} &
\multirow{2}{*}{\textbf{Geometry}} \\
\cmidrule(lr){5-6}
& & & & \textbf{Speaker} & \textbf{Language} & \\
\midrule
$1$ & SLIM~\cite{zhu2024slim} & $2024$ & SDD & \xmark & \xmark & Euclidean \\
$2$ & SafeEar~\cite{li2024safeear} & $2024$ & SDD & \xmark & \xmark & Euclidean \\
$3$ & ASDG~\cite{xie2023domain} & $2024$ & SDD & \xmark & \xmark & Euclidean \\
$4$ & ALDEN~\cite{xu2025alden} & $2025$ & SDD & \cmark & \xmark & Euclidean \\
$5$ & IVSpk-VIB~\cite{dao26_odyssey} & $2026$ & SDD & \cmark & \xmark & Euclidean \\
$6$ & Liu et al.~\cite{liu2026dual} & $2026$ & SDD & \cmark & \xmark & Euclidean \\
$7$ & Poin-HierNet~\cite{yang25l_interspeech} & $2025$ & SDD & \xmark & \xmark & Hyperbolic \\
$8$ & SDML~\cite{xuan2026dis} & $2026$ & ST & \cmark & \xmark & Hyperbolic \\
\midrule
\rowcolor{myblue}
 & \textbf{Ours} & -- & \textbf{ST} & \cmark & \cmark & \textbf{Hyperbolic} \\
\bottomrule[1.5pt]
\end{tabular}}
\vspace{-0.3cm}
\end{table}

\vspace{-0.3cm}
\subsection{Nuisance Factor Disentanglement in Deepfake Tasks}
Disentangled speech representation learning aims to decompose
speech signals into independent and interpretable representations
corresponding to different factors of
variation~\cite{bengio2013representation}. Approaches include variational
autoencoders~\cite{yingzhen2018disentangled},
information bottlenecks~\cite{qian2019autovc},
generative adversarial
networks~\cite{chen2022speaker}, and contrastive
or metric learning~\cite{qian2022contentvec}.

Several recent methods disentangle factors in speech deepfake tasks (Table~\ref{tab:related_positioning}). SLIM~\cite{zhu2024slim} assumes that TTS and VC systems introduce an artificial style--linguistics dependency absent from real speech. It decomposes speech into style and linguistic subspaces and learns their dependency in bonafide speech through self-supervised pretraining, improving generalization to unseen attacks. SafeEar~\cite{li2024safeear} uses a neural audio codec to separate semantic and acoustic information, retaining only the latter. ASDG~\cite{xie2023domain} aggregates real speech via single-sided domain-adversarial learning with a gradient reversal layer (GRL)~\cite{pmlr-v37-ganin15}, separates fake speech using a triplet loss, and thereby generalizes to unseen domains.

Several studies have addressed the role of the speaker factor in particular. ALDEN~\cite{xu2025alden}
decomposes audio into vocoder-specific and vocoder-agnostic features through adversarial training with a GRL, and further separates semantics and speaker identity from the synthetic-relevant features. The study in~\cite{dao26_odyssey} shows that the poor generalization
of spoofing detection systems could be caused by speaker bias and
proposes IVSpk-VIB, a teacher--student method that uses a GRL to
disentangle speaker identity without requiring speaker labels. The work in~\cite{liu2026dual} addresses speaker-identity leakage by decorrelating content and speaker identity embeddings without auxiliary networks or adversarial dynamics,
and outperforms GRL in cross-dataset evaluation.

A commonality among the above methods is their reliance on Euclidean geometry, which does not explicitly model the hierarchical structure of synthesis sources. To address this, some initial studies have turned to hyperbolic geometry~\cite{nickel2017poincare}. Poin-HierNet~\cite{yang25l_interspeech} constructs domain-invariant hierarchical representations in the Poincar\'e sphere for speech deepfake detection (SDD), without disentangling any speech factor. Our preliminary study~\cite{xuan2026dis} was the first to address speaker disentanglement in source verification, proposing a metric-learning framework with two loss functions based, respectively, on Chebyshev polynomial approximation~\cite{clenshaw1955note} and
Riemannian geometry~\cite{chavel1995riemannian} to learn
speaker-invariant source embeddings.

\emph{The above disentanglement methods target SDD in Euclidean space, and the hyperbolic approach in~\cite{yang25l_interspeech} does not disentangle any speech factor. Our preliminary study~\cite{xuan2026dis} addresses source verification, but only for the speaker factor and without a general formal task definition or a comprehensive evaluation benchmark. The present work establishes a unified formulation of disentangled speech deepfake source verification (Section~\ref{sec:problem}), proposes a modular hyperbolic embedding framework that disentangles the speaker or the language factor in a plug-and-play manner, with two theoretically grounded loss functions (Section~\ref{sec:method}), and designs evaluation protocols for nuisance-factor disentanglement (Sections~\ref{subsec:speaker_protocols} and~\ref{subsec:lang_protocols}).}

\section{Disentangled Deepfake Source Verification}
\label{sec:problem}

Before presenting our proposed methodology, we formalize the general setup of deepfake source verification, including the desirable properties of an ideal, perfectly disentangled system.

\subsection{Source Tracing as a Pairwise Detection Task}
\label{subsec:conventional}

Let $(\mathbf{x},y)$ denote an utterance $\mathbf{x}\in\mathcal{X}$ and its ground-truth class label $y\in\mathcal{Y}$. Here, $y$ identifies the generator (source) of $\mathbf{x}$ and may refer either to a synthesizer family (such as \verb|vits| or \verb|tacotron2|) or to a specific set of model weights (such as \verb|parler_tts_large_v1| or \verb|ljspeech-tacotron2-DCA|).

The training and evaluation datasets are denoted by
\begin{equation}
    \begin{aligned}
        \mathcal{D}_{\mathrm{trn}}&=\{(\mathbf{x}_{i},y_{i})\}_{i=1}^{N_{\mathrm{trn}}}\!\sim P_{\mathrm{trn}}(\mathbf{x},y)\\
    \mathcal{D}_{\mathrm{eva}}&=\{(\mathbf{x}_{j},y_{j})\}_{j=1}^{N_{\mathrm{eva}}}\!\sim P_{\mathrm{eva}}(\mathbf{x},y),
    \end{aligned}
    \label{eq:ptrn-peva-simple}
\end{equation}
drawn independently from underlying unknown distributions, with label sets $\mathcal{Y}^{\mathrm{trn}},\mathcal{Y}^{\mathrm{eva}}\subseteq\mathcal{Y}$. When $\mathcal{Y}^{\mathrm{eva}}\subseteq\mathcal{Y}^{\mathrm{trn}}$ (i.e., all test-time sources are known at the training time), the setup is called \emph{closed-set}. When $\mathcal{Y}^{\mathrm{eva}}\setminus\mathcal{Y}^{\mathrm{trn}}\neq\varnothing$ it is \emph{open-set}. While early deepfake source tracing studies assumed a closed-set setting for simplicity, recent studies ~\cite{BUT196844,klein25_interspeech-open-set,falez25_interspeech,rubio2026openset, XIE2026134675} have increasingly adopted the open-set setting, following automatic speaker recognition evaluation (SRE) campaigns conducted by the National Institute of Standards and Technology (NIST)~\cite{singer26_odyssey-SRE2024}. This better reflects operational deployment, where new synthesis models emerge continually and cannot be assumed to be available during training. 

Evaluation of speech deepfake source tracing is naturally formulated as a verification task, similar to speaker verification in the NIST SRE series. A \emph{trial} consists of two utterances: a \emph{reference} utterance $\mathbf{x}^{r}$ with a known source label $y^{r}$, and a \emph{test} utterance $\mathbf{x}^{t}$ with an unknown source label $y^{t}$. In practice, multiple reference utterances from the same source may be available, forming a \emph{reference set} $\mathcal{R}:=\{\mathbf{x}^{r}_{1},\ldots,\mathbf{x}^{r}_{M}\}$ with a common source label $y^{r}$. Source verification aims to accept or reject the null hypothesis that $\mathbf{x}^{t}$ shares the source label of the utterances in $\mathcal{R}$. In practice, a source verification system computes a \emph{similarity score} $s(\mathcal{R},\mathbf{x}^{t};\mathbf{w})$, where $\mathbf{w}\in\mathcal{W}$ denotes the parameters (such as weights of a neural network). The final binary decision is made by comparing the score with a \emph{detection threshold} $\xi$:
\begin{equation}
\left\{
\begin{aligned}
H_{0}&:\; y^{t}=y^{r}\;\;\text{(same source)},\\
H_{1}&:\; y^{t}\neq y^{r}\;\;\text{(different source)}
\end{aligned}
\right.
\;\;\;\;
s(\mathcal{R},\mathbf{x}^{t};\mathbf{w})
\underset{\text{decide}\; H_{1}}{\overset{\text{decide}\;H_{0}}{\gtrless}}\xi.
\label{eq:pairwise-detection}
\end{equation}

Although source tracing is sometimes formulated as an identification task (``Which source generated $\mathbf{x}^{t}$?'') with a separately trained out-of-class detector to accommodate unknown sources~\cite{klein25_interspeech-open-set,falez25_interspeech,XIE2026134675}, verification provides a more fundamental formulation: it allows identification to be decomposed into pairwise tests, one for each hypothesized source. We focus solely on the verification task in~\eqref{eq:pairwise-detection}.

\subsection{Confounding Through Nuisance Factors}
\label{subsec:extended}

A canonical (but simplified) source tracing formulation assumes that any variation in $\mathbf{x}$ beyond $y$ is either irrelevant or identically distributed during training and evaluation, i.e., $P_{\mathrm{trn}}(\cdot)=P_{\mathrm{eva}}(\cdot)$. Although an evaluation benchmark can be designed to enforce these assumptions by matching speaker and language distributions across the training and test sets, this assumption may not hold in operational deployments. In our setup, each utterance is associated with an additional \emph{nuisance factor label} $z\in\mathcal{Z}$, which is not the decision target but may be entangled with $y$ in the training data. We consider one nuisance factor at a time (speaker or language identity), denoted by $z$.

The more complete view of the data is therefore
\begin{equation}
    \begin{aligned}
    \mathcal{D}_{\mathrm{trn}} &= \{(\mathbf{x}_{i}, y_{i}, z_{i})\}_{i=1}^{N_{\mathrm{trn}}}
        \sim P_{\mathrm{trn}}(\mathbf{x}, y, z), \\
    \mathcal{D}_{\mathrm{eva}} &= \{(\mathbf{x}_{j}, y_{j}, z_{j})\}_{j=1}^{N_{\mathrm{eva}}}
        \sim P_{\mathrm{eva}}(\mathbf{x}, y, z),
    \end{aligned}
    \label{eq:ptrn-peva}
\end{equation}
with nuisance-label sets $\mathcal{Z}^{\mathrm{trn}}, \mathcal{Z}^{\mathrm{eva}} \subseteq \mathcal{Z}$. Ignoring $z$, as in~\eqref{eq:ptrn-peva-simple}, is defendable only when (i)~$z \perp\!\!\!\perp y$ under both $P_{\mathrm{trn}}$ and $P_{\mathrm{eva}}$, so $z$ carries no information about $y$, and (ii)~$P_{\mathrm{trn}}(z) = P_{\mathrm{eva}}(z)$, so $z$ induces no covariate shift.
In practice, both (i) and (ii) may be violated. Consider language as the nuisance factor. Suppose that, under $P_{\mathrm{trn}}$, one source (say, \verb|vits|) is represented predominantly by English samples, while another (say, \verb|tacotron2|) is represented predominantly by Spanish samples. Then $z$ and $y$ are statistically dependent under $P_{\mathrm{trn}}$, allowing language cues in $\mathbf{x}$ to act as shortcut~\cite{geirhos2020shortcut} predictors of $y$, violating (i). Similarly, if the evaluation data contains Finnish and Mandarin samples absent from the training data, $P_{\mathrm{trn}}(z)\neq P_{\mathrm{eva}}(z)$, violating (ii). In this case, a model trained on $P_{\mathrm{trn}}$ may rely on language cues that do not transfer to $P_{\mathrm{eva}}$ and are not intrinsically informative about the source.

\subsection{Ideal Disentangled Scoring}
\label{subsec:ideal}

An ideal source verification system should maximize the separation between the score distributions for same-source and different-source pairs, with higher scores for the former. Consider a random trial $(\mathcal{R},\mathbf{x}^{t})$ with reference
and test labels $(y^{r},z^{r})$ and $(y^{t},z^{t})$, respectively, and let $s$ denote a realization of the random similarity score $S := s(\mathcal{R},\mathbf{x}^{t};\mathbf{w})$, with label-conditioned probability density function $p(s|\cdot)$. Perfectly disentangled source verification score distributions satisfy
\begin{equation}
   p\!\left(s\mid y^{r},y^{t},z^{r},z^{t}\right)
   \;=\;
   p\!\left(s\mid y^{r},y^{t}\right),
    \label{eq:ideal-invariance}
\end{equation}
i.e., for any fixed label configuration $(y^{r},y^{t})$, the score distribution does not depend on which speakers or languages appear on either side of the trial. 
In our practical instantiation of~\eqref{eq:pairwise-detection}, each utterance is represented by a fixed-dimensional \emph{source embedding} $\boldsymbol{\phi}(\mathbf{x}) \in \mathbb{R}^{D}$. The score is the cosine similarity between the test and the (average) reference embedding,
\begin{equation}
s(\mathcal{R},\mathbf{x}^{t};\mathbf{w})
= \cos\!\left(
\bar{\boldsymbol{\phi}}(\mathcal{R}),
\boldsymbol{\phi}(\mathbf{x}^{t})
\right),
\label{eq:cosine-score}
\end{equation}
where $\bar{\boldsymbol{\phi}}(\mathcal{R})=\tfrac{1}{M}\sum_{m=1}^{M}\boldsymbol{\phi}(\mathbf{x}^{r}_{m})$ denotes the average reference embedding, and $\mathbf{w}$ denotes the trainable parameters of $\boldsymbol{\phi}$.

We characterize the ideal properties of $\boldsymbol{\phi}$ needed for the score~\eqref{eq:cosine-score} to satisfy~\eqref{eq:ideal-invariance} through the joint law of $(\mathbf{X},Y,Z,\boldsymbol{\Phi})$, where $\boldsymbol{\Phi}\triangleq\boldsymbol{\phi}(\mathbf{X})$. We express these properties as conditional independence statements or, where convenient, in terms of mutual information $I(\cdot\,;\,\cdot)$~\cite{CoverThomas2006, AchilleSoatto2018}. These are \emph{structural} design targets that theoretically motivate the use of auxiliary nuisance encoders, rather than our training objective.
Following~\cite{AchilleSoatto2018}, an ideal source embedding satisfies:

\begin{tcolorbox}[enhanced,
  colback=boxgreen!6, colframe=boxgreen,
  boxrule=0.8pt, arc=2pt,
  attach boxed title to top left={xshift=3mm, yshift=-\tcboxedtitleheight/2},
  boxed title style={colback=boxgreen, colframe=boxgreen, sharp corners,
                     boxrule=0pt},
  coltitle=white, fonttitle=\bfseries,
  top=\tcboxedtitleheight/2+2pt, bottom=3pt, left=4pt, right=4pt,
  title=Structural Properties of Ideal Source Embedding]
\begin{itemize}
\item[\textbf{(E1)}] \textbf{Source sufficiency}:
    $Y\!\perp\!\!\!\perp\!\mathbf{X}\!\mid\!\boldsymbol{\Phi}$, or
    $p(y\!\mid\!\boldsymbol{\phi},\!\mathbf{x})= p(y \mid \boldsymbol{\phi})$,
    or $I(Y;\mathbf{X}) = I(Y;\boldsymbol{\Phi})$. \emph{The embedding
    preserves all source-relevant information in $\mathbf{X}$.}
\item[\textbf{(E2)}] \textbf{Source-conditional nuisance invariance}:
    $\boldsymbol{\Phi} \perp\!\!\!\perp Z \mid Y$, or
    $p(\boldsymbol{\phi} \mid y, z) = p(\boldsymbol{\phi} \mid y)$
    for every $(y,z)$ in the joint support. \emph{Given the source, the embedding carries no residual information about the nuisance.}
\item[\textbf{(E3)}] \textbf{Source discriminability}:
    $I(Y;\boldsymbol{\Phi}) > 0$ \emph{to rule out trivial constant embedding, which satisfies~(E2).}
\end{itemize}
\end{tcolorbox}

Here,~(E1) and~(E2) are direct analogues of the \emph{sufficiency} and \emph{invariance} conditions in~\cite{AchilleSoatto2018}, respectively, while~(E3) is a minimal non-degeneracy requirement. Although these properties characterize an ideal source embedding, they do not specify how to obtain one. Enforcing~(E2) directly is difficult because the categorical label $z$ captures only a coarse summary of the rich nuisance variation in $\mathbf{x}$ (e.g., voice quality, prosody, channel, and phonotactics). We therefore use an \emph{auxiliary embedding} $\boldsymbol{\psi}(\mathbf{x})\in\mathbb{R}^{D'}$, extracted by an external, pretrained, frozen nuisance-specific encoder for speaker or language, depending on $z$. The Appendix provides a formal justification for this design choice. Importantly, auxiliary nuisance embeddings are required only during training: the cosine score~\eqref{eq:cosine-score} depends solely on $\boldsymbol{\phi}$, so the nuisance encoder adds no test-time computational cost.

\begin{figure*}[!t]
    \centering
    \includegraphics[width=0.95\textwidth]{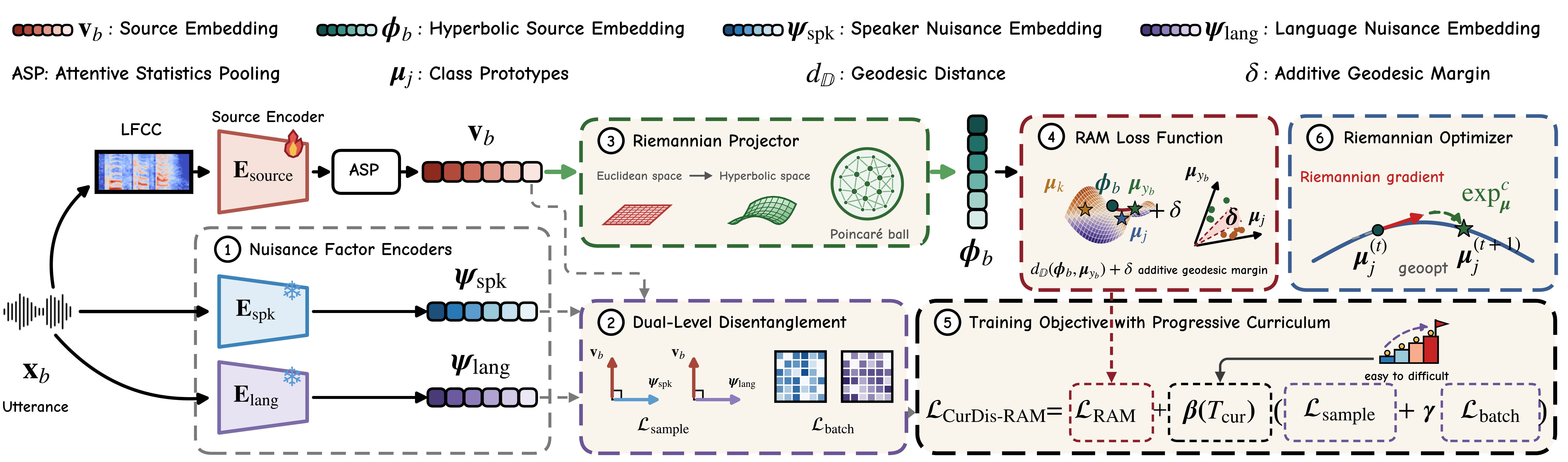}
    \caption{Overview of the proposed hyperbolic embedding framework at the training stage, comprising \ding{172} nuisance factor encoders (either speaker or language), \ding{173} dual-level disentanglement, \ding{174} Riemannian projector, \ding{175} RAM loss function, \ding{176} training objective with progressive curriculum, and \ding{177} Riemannian optimizer. The inference stage is much simplified, with no need for frozen nuisance encoders, which ensures low computational complexity.}
    \label{fig:framework00}
    \vspace{-0.40cm}
\end{figure*}

\section{Preliminaries: Riemannian Geometry of Hyperbolic Space}

\label{sec:prelim}

Our method embeds deepfake sources in hyperbolic space, whose exponential volume growth supports compact representations of hierarchical relationships. Here, we cover the mathematical foundations of hyperbolic spaces, which admit several equivalent analytic models~\cite{cannon1997hyperbolic}, including the Poincar\'{e} ball, Poincar\'{e} half-space, Lorentz, Klein, and hemisphere models. We adopt the \emph{Poincar\'{e} ball model}~\cite{nickel2017poincare,ganea2018hyperbolic} because of its simple metric form, ease of implementation in neural networks~\cite{nickel2017poincare}, and prior successful use in speech tasks~\cite{yang25l_interspeech,fang2026}. We review only the operations essential to our model; the interested reader is pointed to~\cite{cannon1997hyperbolic,ungar2009gyrovector} for further detail.

The Poincar\'{e} ball model in $d$-dimensional hyperbolic space is denoted by $(\mathbb{D}_c^d, g^{\mathbb{D}})$, where $\mathbb{D}_c^d := \{\mathbf{u}\in\mathbb{R}^d :
c\|\mathbf{u}\|^2 < 1\}$ is the manifold with curvature
parameter $c > 0$, and where $g^{\mathbb{D}}$ is the Riemannian
metric defined by
$g_{\mathbf{u}}^{\mathbb{D}} = (\lambda_{\mathbf{u}}^{c})^{2}
g^{E}$, with
$\lambda_{\mathbf{u}}^{c} := 2/(1-c\|\mathbf{u}\|^{2})$
being the so-called \emph{conformal factor} at a point $\mathbf{u}$ and $g^{E}\!=\!\mathbf{I}_d$ denoting the Euclidean metric tensor\footnote{A \emph{metric tensor} is a matrix $G$ that defines inner products and lengths: $\langle \mathbf{u},\mathbf{v}\rangle_G=\mathbf{u}^{\mathsf T}G\mathbf{v}$ and $\|\mathbf{u}\|_G^2=\mathbf{u}^{\mathsf T}G\mathbf{u}$. In standard Euclidean $d$-variate coordinates, $G=g^E=\boldsymbol{I}_d$, so these reduce to the usual dot product and squared Euclidean norm.}. Thus, local distances scale by $\lambda_{\mathbf{u}}^{c}$, which diverges at the boundary. The curvature parameter controls a tradeoff: as $c\to 0$, the ball approaches Euclidean space; larger $c$ enables finer hierarchical separation but destabilizes floating-point computations near the boundary, where the conformal factor is unbounded~\cite{mishne2023numerical,bdeir2026robust}.

Hyperbolic curvature requires adapting standard vector operations, such as addition and scalar multiplication, to the space's geometry. We use the so-called \emph{M\"obius gyrovector space} formalism~\cite{ryohei2020hyperbolic} to define these operations on the Poincar\'{e} ball. To this end, let $\mathbf{u}_1, \mathbf{u}_2 \in \mathbb{D}_c^d$ denote two arbitrary vectors on the Poincar\'{e} ball. The three key operations are defined as follows.

\noindent\textbf{M\"obius addition} of
$\mathbf{u}_1, \mathbf{u}_2 \in \mathbb{D}_c^d$ is defined as
\begin{equation}
\mathbf{u}_1 \oplus_c \mathbf{u}_2 =
\frac{\big(1 + 2c\langle \mathbf{u}_1, \mathbf{u}_2\rangle + c\lVert \mathbf{u}_2\rVert^2\big)\mathbf{u}_1
+ \big(1 - c\lVert \mathbf{u}_1\rVert^2\big)\mathbf{u}_2}
{1 + 2c\langle \mathbf{u}_1, \mathbf{u}_2\rangle + c^2\lVert \mathbf{u}_1\rVert^2 \lVert \mathbf{u}_2\rVert^2},
\label{eq:mobius}
\end{equation}
where $\langle\cdot,\cdot\rangle$ denotes the Euclidean inner product.

\noindent\textbf{Distances} are measured through the induced hyperbolic (geodesic) distance (length of the shortest path)
as
\begin{equation}
\label{eq:hyperbolic-distance}
D_{\mathrm{hyp}}(\mathbf{u}_1, \mathbf{u}_2) = \frac{2}{\sqrt{c}}\,
\operatorname{arctanh}\!\left(\sqrt{c}\,\lVert -\mathbf{u}_1 \oplus_c \mathbf{u}_2\rVert\right).
\end{equation}
In the limit $c\to 0$, $D_{\mathrm{hyp}}(\mathbf{u}_1,\mathbf{u}_2)=2\lVert\mathbf{u}_1-\mathbf{u}_2\rVert$, yielding the (scaled) Euclidean distance.

\noindent\textbf{Exponential map} defines a bijection from Euclidean space to the Poincar\'e ball, establishing a one-to-one correspondence between the two geometries.
For a fixed base point $\mathbf{p}\in\mathbb{D}_c^d$ and a
Euclidean embedding $\mathbf{v}\in\mathbb{R}^d$, the exponential
map $\exp_{\mathbf{p}}^c:\mathbb{R}^d\to\mathbb{D}_c^d$ is
defined as
\begin{equation}
\exp_{\mathbf{p}}^c(\mathbf{v}) = \mathbf{p} \oplus_c \left(
\tanh\!\left(\sqrt{c}\,\frac{\lambda_{\mathbf{p}}^{c}\,\lVert \mathbf{v}\rVert}{2}\right)
\frac{\mathbf{v}}{\sqrt{c}\,\lVert \mathbf{v}\rVert}
\right).
\label{eq:expmap}
\end{equation}
Following~\cite{ermolov2022hyperbolic}, we set $\mathbf{p}=\mathbf{0}$, which simplifies~\eqref{eq:expmap}.

During training, these operations enter our method as follows:
the Euclidean source embedding $\mathbf{v}$ is clipped by norm
(Section~\ref{subsec:projector}) and lifted onto the
Poincar\'{e} ball via~\eqref{eq:expmap}, so that embeddings remain within the ball. The class prototypes reside on
the ball and are updated with Riemannian optimizers from the
open-source geoopt library~\cite{kochurov2020geoopt}. Since the RAM loss function (Section~\ref{subsec:loss}) operates on geodesic distances~\eqref{eq:hyperbolic-distance}, no mapping back to Euclidean space is required.

\section{Proposed Methodology}
\label{sec:method}

Our proposed framework instantiates the open-set speech deepfake source tracing with speaker or language disentanglement in the representation space. In the following, we detail the six processing blocks
labeled \ding{172}--\ding{177} in Fig.~\ref{fig:framework00}.
First, the acoustic feature extractor converts an utterance
$\mathbf{x}$ into a sequence of linear log filterbank features. The MFA-Conformer source encoder~\cite{zhang22h_interspeech}, which combines convolution for local artifact cues (such as unnatural emphasis and intonation) with self-attention for global ones (such as over-smoothed $F_{0}$ and spectral trajectories), summarizes each utterance into the source embedding $\mathbf{v}\in\mathbb{R}^{d}$ via attentive statistics pooling~\cite{okabe18_interspeech}.

The following subsections describe the framework’s key design elements: nuisance encoding, dual-level disentanglement, hyperbolic source embeddings, and progressive training and optimization.

\vspace{-0.30cm}
\subsection{Nuisance Factor Encoders} 
\label{subsec:nuisance}

Alongside the source encoder, our architecture includes a nuisance-suppression branch (lower part of Fig.~\ref{fig:framework00}) that uses a frozen, pretrained encoder to produce an utterance-level \emph{nuisance embedding}. In principle, this branch supports plug-in encoders for arbitrary nuisance variables. To demonstrate encoder agnosticism, we consider two nuisance factors:
\begin{itemize}
    \item \ding{172} \textbf{Speaker:} A pretrained speaker-recognition encoder $E_{\mathrm{spk}}$ extracts $\boldsymbol{\psi}_{\mathrm{spk}}$.
    \item \ding{173} \textbf{Language:} A pretrained language-identification encoder $E_{\mathrm{lang}}$ extracts $\boldsymbol{\psi}_{\mathrm{lang}}$.
\end{itemize}
Both nuisance factor encoders are pre-trained externally and kept frozen throughout training of the source tracing model. The unified framework design can be extended to any encoder satisfying these conditions. Detailed nuisance factor encoder configurations are given in Section~\ref{subsec:nuisancencoders}.

\vspace{-0.25cm}
\subsection{Dual-Level Disentanglement}
\label{subsec:dual}
Inspired by~\cite{liu2026dual}, we suppress statistical dependence
between the source embedding $\mathbf{v}$ and the nuisance
embedding $\boldsymbol{\psi}$ at both sample and batch levels.
\emph{Sample-level cosine orthogonality} in Eq.~\eqref{eq:sample} removes directional correlation between embedding pairs but not cross-dimensional dependencies. Inspired by self-supervised decorrelation~\cite{zbontar2021barlow}, the \emph{batch-level cross-correlation regularizer} in Eq.~\eqref{eq:batch} removes linear cross-dimensional correlations within mini-batches (but may miss per-sample entanglement). We combine them in the proposed dual-level disentanglement approach.
Let $\{\mathbf{x}_{1},\ldots,\mathbf{x}_{B}\}$ denote a
mini-batch of $B$ training utterances, where utterance
$\mathbf{x}_{b}$ has source label $y_{b}$, source embedding
$\mathbf{v}_{b}\in\mathbb{R}^{d}$, and auxiliary nuisance
embedding
$\boldsymbol{\psi}_{b}=\boldsymbol{\psi}(\mathbf{x}_{b})\in\mathbb{R}^{d}$.
Here, $\boldsymbol{\psi}\in\{\boldsymbol{\psi}_{\mathrm{spk}},
\boldsymbol{\psi}_{\mathrm{lang}}\}$ denotes the speaker or
language embedding, and $d$ is the embedding dimension.

\begin{figure}[!t]
\centering
\setlength{\abovecaptionskip}{2pt}
\includegraphics[width=\columnwidth]{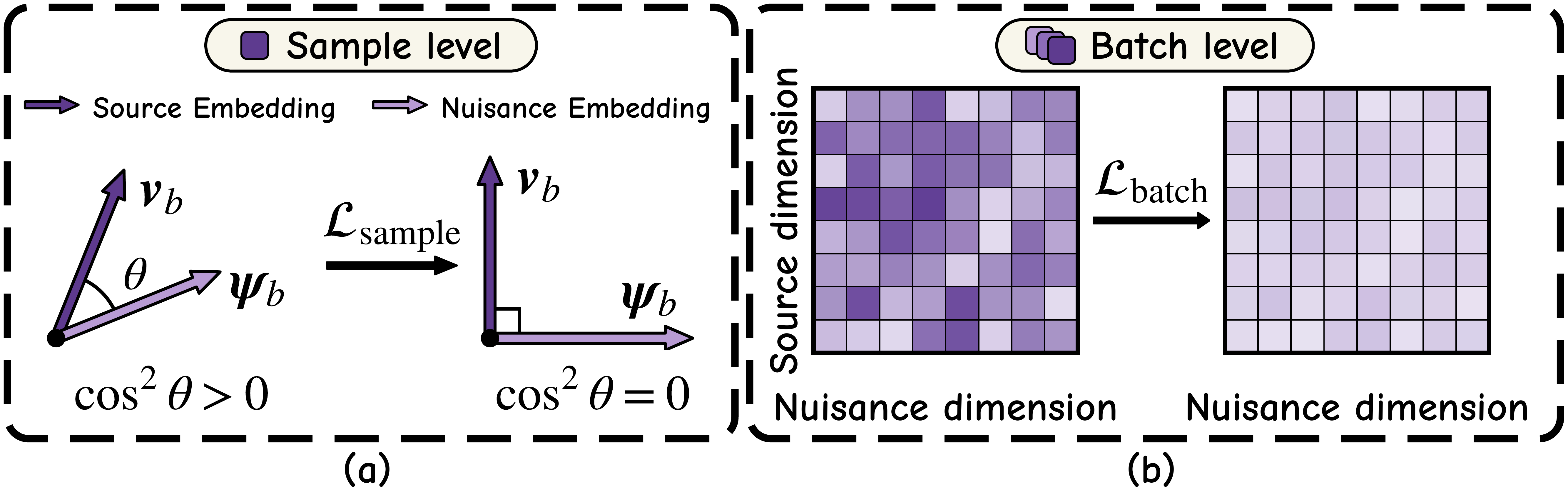}
\caption{Proposed dual-level disentanglement.
(a)~Sample-level squared cosine orthogonality:
Eq.~\eqref{eq:sample} drives each embedding pair
$(\mathbf{v}_{b},\boldsymbol{\psi}_{b})$ toward a right angle
($\theta=90^{\circ}$, $\cos^{2}\theta=0$).
(b)~Batch-level cross-correlation regularization:
Eq.~\eqref{eq:batch} suppresses all entries of the
cross-correlation matrix, illustrated by reduced color
intensity from left to right. Darker purple cells denote stronger
entanglement between source and nuisance dimensions.}
\label{fig:dual-level}
\end{figure}

\noindent\textbf{1) Sample-Level Squared Cosine Orthogonality} 
is defined as the average squared cosine similarity between $\mathbf{v}_{b}$ and $\boldsymbol{\psi}_{b}$:
\begin{equation}
\mathcal{L}_{\mathrm{sample}}
=\frac{1}{B}\sum_{b=1}^{B}
\left(
\frac{\mathbf{v}_{b}^{\mathsf{T}}\boldsymbol{\psi}_{b}}
{\lVert\mathbf{v}_{b}\rVert_{2}\,
 \lVert\boldsymbol{\psi}_{b}\rVert_{2}}
\right)^{\!2}
=\frac{1}{B}\sum_{b=1}^{B}
\cos^{2}\!\big(\mathbf{v}_{b},\boldsymbol{\psi}_{b}\big).
\label{eq:sample}
\end{equation}
Assuming nonzero embeddings, the loss vanishes exactly at
\textit{pairwise orthogonality},
$\cos(\mathbf{v}_{b},\boldsymbol{\psi}_{b})=0,\;\forall
b=1,\ldots,B$, and penalizes positive and negative alignment
symmetrically, as illustrated in Fig.~\ref{fig:dual-level}.

\noindent\textbf{2) Batch-Level Cross-Correlation Regularization} is inspired by \cite{liu2026dual}, where cross-\emph{covariance} regularization was used to penalize correlations between individual dimensions of the content and speaker embeddings. By contrast, we use cross-correlation as a scale-invariant alternative: each dimension is scaled by its empirical standard deviation, which removes sensitivity to coordinate magnitudes while preserving the penalty on linear dependence.

Let
$\mathcal{B}_{k}=\{b \mid y_{b}=k\}$ index the utterances of source $k$.
We compute the class-conditional means
$\bar{\mathbf{v}}_{k}=(1/|\mathcal{B}_{k}|)\sum_{b\in\mathcal{B}_{k}}\mathbf{v}_{b}$ and
$\bar{\boldsymbol{\psi}}_{k}=(1/|\mathcal{B}_{k}|)\sum_{b\in\mathcal{B}_{k}}\boldsymbol{\psi}_{b}$,
the within-source centered embeddings
$\widetilde{\mathbf{v}}_{b}=\mathbf{v}_{b}-\bar{\mathbf{v}}_{y_{b}}$ and
$\widetilde{\boldsymbol{\psi}}_{b}=\boldsymbol{\psi}_{b}-\bar{\boldsymbol{\psi}}_{y_{b}}$,
and, for each source dimension $i$ and nuisance dimension $j$, the centered dimension-level vectors $\widetilde{\mathbf{v}}_{\cdot i} =[\widetilde{v}_{1i},\ldots,\widetilde{v}_{Bi}]^{\mathsf{T}}$ and $\widetilde{\boldsymbol{\psi}}_{\cdot j} =[\widetilde{\psi}_{1j},\ldots,\widetilde{\psi}_{Bj}]^{\mathsf{T}} \in\mathbb{R}^{B}$. The within-source sample
cross-correlation~\cite{papoulis1991probability} between
dimensions $i$ and $j$ is then, by definition,
\begin{equation}
C_{ij}
=\frac{\sum_{b=1}^{B}\widetilde{v}_{bi}\,\widetilde{\psi}_{bj}}
{\sqrt{\sum_{b=1}^{B}\widetilde{v}_{bi}^{2}}
 \sqrt{\sum_{b=1}^{B}\widetilde{\psi}_{bj}^{2}}}
=\frac{\widetilde{\mathbf{v}}_{\cdot i}^{\mathsf{T}}
\widetilde{\boldsymbol{\psi}}_{\cdot j}}
{\lVert\widetilde{\mathbf{v}}_{\cdot i}\rVert_{2}\,
 \lVert\widetilde{\boldsymbol{\psi}}_{\cdot j}\rVert_{2}}.
\label{eq:corr-entry}
\end{equation}
Collecting these correlations for all $i,j=1,\ldots,d$ gives the
correlation matrix $\mathbf{C}\in\mathbb{R}^{d\times d}$. We aim to minimize correlation between source and nuisance
dimensions, which corresponds to penalizing the norm of
$\mathbf{C}$, as illustrated in Fig.~\ref{fig:dual-level}. Inspired by cross-correlation
regularization in self-supervised
learning~\cite{zbontar2021barlow}, we define batch-level cross-correlation loss as the squared Frobenius norm of this matrix:
\begin{equation}
\mathcal{L}_{\mathrm{batch}}
=\frac{1}{d^{2}}\|\mathbf{C}\|_{F}^{2}
=\frac{1}{d^{2}}\sum_{i,j=1}^{d}C_{ij}^{2}
=\frac{1}{d^{2}}\sum_{i,j=1}^{d}
\cos^{2}\!\big(\widetilde{\mathbf{v}}_{\cdot i},
\widetilde{\boldsymbol{\psi}}_{\cdot j}\big).
\label{eq:batch}
\end{equation}
The losses at both levels are therefore sums of squared cosine
similarities, the sample-level loss of Eq.~\eqref{eq:sample}
between paired sample vectors in $\mathbb{R}^{d}$, and the
batch-level loss of Eq.~\eqref{eq:batch} between all $d\times d$
pairs of dimension-level vectors in
$\mathbb{R}^{B}$.

\noindent\textbf{3) Combined Dual-Level Disentanglement Term}, with squared cosine similarity at the sample level and squared cross-correlation at the batch level, is defined as
\begin{equation}
\begin{aligned}
\mathcal{L}_{\mathrm{dis}}
&= \underbrace{\frac{1}{B}\sum_{b=1}^{B}
\left(
\frac{\mathbf{v}_{b}^{\mathsf{T}}\boldsymbol{\psi}_{b}}
{\lVert\mathbf{v}_{b}\rVert_{2}\,\lVert\boldsymbol{\psi}_{b}\rVert_{2}}
\right)^{\!2}}_{\text{sample-level squared cosine}} \\
&\quad
+ \frac{\gamma}{d^{2}}
\underbrace{\sum_{i=1}^{d}\sum_{j=1}^{d}
\left(
\frac{\widetilde{\mathbf{v}}_{\cdot i}^{\mathsf{T}}
\widetilde{\boldsymbol{\psi}}_{\cdot j}}
{\lVert\widetilde{\mathbf{v}}_{\cdot i}\rVert_{2}\,
 \lVert\widetilde{\boldsymbol{\psi}}_{\cdot j}\rVert_{2}}
\right)^{\!2}}_{\text{batch-level squared cross-correlation}},
\end{aligned}
\label{eq:dis}
\end{equation}
where $\gamma$ balances the two disentanglement levels and is
selected on the development set (Table~\ref{tab:hyperparams}).
For readers wishing to peek ahead at the empirical impact,
Table~\ref{tab:ablation} presents the corresponding ablation
study.

\setlength{\textfloatsep}{8pt plus 2pt minus 2pt}

\vspace{-0.3cm}
\subsection{Riemannian Projector}
\label{subsec:projector}

Our Riemannian projector consists of a projection function
(defined in~\eqref{eq:proj}) and the exponential
map~\eqref{eq:expmap} with $\mathbf{p}=\mathbf{0}$,
which jointly convert each Euclidean source embedding
$\mathbf{v}$ into its hyperbolic counterpart
$\boldsymbol{\phi}=\exp_{\mathbf{0}}^{c}(\mathrm{proj}(\mathbf{v}))$.
For large $\lVert\mathbf{v}\rVert$, the $\tanh$
in~\eqref{eq:expmap} saturates and places embeddings numerically
on the Poincar\'e ball boundary, where geodesic distances
diverge and gradients vanish~\cite{guo2022clipped}. As a remedy, we
follow~\cite{guo2022clipped} to clip the Euclidean embedding
by norm before the exponential map. The resulting projection
function is
\begin{equation}
\mathrm{proj}(\mathbf{u}) = \mathbf{u} \cdot \min\!\left(1,
\frac{1-\varepsilon}{\sqrt{c}\cdot\max(\lVert \mathbf{u}\rVert,\,\delta_0)}\right),
\label{eq:proj}
\end{equation}
where $\varepsilon > 0$ avoids numerical instability and
$\delta_0 > 0$ is a flooring parameter introduced to prevent
division by zero. Nuisance factor disentanglement (Section~\ref{subsec:dual}) operates on $\mathbf{v}$ because cosine similarity and cross-correlation are Euclidean operations, whereas the proposed RAM loss (described next) operates on $\boldsymbol{\phi}$ using geodesic distances. Since the exponential map at the origin~\eqref{eq:expmap} rescales $\mathbf{v}$ by a positive scalar, it preserves direction, so angular structure imposed on $\mathbf{v}$ transfers to $\boldsymbol{\phi}$.

\vspace{-0.30cm}
\subsection{RAM Loss Function}
\label{subsec:loss}

The standard AAM-Softmax loss~\cite{deng2019arcface} is designed to improve intra-class compactness while increasing inter-class separability. For a mini-batch of $B$ utterances indexed by $b\in\{1,\ldots,B\}$, where $y_{b}\in\{1,\ldots,K\}$ denotes the source generator of the $b$-th sample, it is defined as
\begin{equation}
\label{eq:aam_softmax}
\mathcal{L}_{\mathrm{AAM}}=-\frac{1}{B}\sum_{b=1}^{B}\log\frac{e^{s\cos(\theta_{b,y_{b}}+m)}}{e^{s\cos(\theta_{b,y_{b}}+m)}+\sum_{j=1,\,j\neq y_{b}}^{K}e^{s\cos\theta_{b,j}}},
\end{equation}
where $\theta_{b,j}$ denotes the angle between the source embedding $\mathbf{v}_{b}$ and the class weight vector, or prototype, $\mathbf{W}_{j}$. In particular, $\theta_{b,y_b}$ is the angle corresponding to the target class $y_b$. The parameters $s$ and $m$ denote the scale factor and additive angular margin, respectively. 

In our method, we replace the cosine similarity in~\eqref{eq:aam_softmax}
with negative geodesic distance in hyperbolic space. Motivated by~\cite{fang2026}, we add an additive margin penalty $\delta$ on the geodesic distance of positive samples to enhance inter-class separation. Given hyperbolic source embedding $\boldsymbol{\phi}_{b}$ and trainable class center
$\boldsymbol{\mu}_{j}$ (projected by~\eqref{eq:proj}), we
compute their hyperbolic distance
$d_{b,j}=D_{\mathrm{hyp}}(\boldsymbol{\phi}_{b},\boldsymbol{\mu}_{j})$,
through~\eqref{eq:hyperbolic-distance}. Formally, the proposed \textbf{R}iemannian \textbf{A}dditive-\textbf{M}argin softmax (\textbf{RAM}) loss function is defined as
\begin{equation}
\mathcal{L}_{\mathrm{RAM}}=-\frac{1}{B}\sum_{b=1}^{B}\log\frac{e^{-\tau\left(d_{b,y_{b}}+\delta\right)}}{e^{-\tau\left(d_{b,y_{b}}+\delta\right)}+\sum_{j=1,\,j\neq y_{b}}^{K}e^{-\tau\,d_{b,j}}},
\label{eq:riem-aam}
\end{equation}
where $\tau>0$ denotes distance scale factor and $\delta$
additive geodesic distance margin, similar in role to the scale factor
$s$ and additive angular margin $m$ in Eq.~\eqref{eq:aam_softmax}. The additive geodesic margin pulls positive samples toward their class prototypes and increases the misclassification penalty, promoting more discriminative embeddings while preserving hierarchical information. Table~\ref{tab:hyperparams} summarizes the control parameters of the baseline and the proposed loss functions, along with their selection strategies.

\vspace{-0.30cm}
\subsection{Training Objective with Progressive Curriculum Strategy}
\label{subsec:obj}
The complete training loss combines RAM~\eqref{eq:riem-aam}, which forms compact, well-separated source clusters in hyperbolic space, with the dual-level disentanglement loss~\eqref{eq:dis}, which suppresses residual speaker or language information in source embeddings. 
A practical challenge is balancing the two terms for stable training. Recall that Eq.~\eqref{eq:dis} uses no source labels and only penalizes dependence between source and nuisance embeddings. Thus, this loss can be trivially minimized by suppressing \emph{all} embedding variability, including source-discriminative information, risking collapse rather than learning compact, well-separated source clusters. Without a curriculum strategy, the disentanglement loss is fully active from the start of training, when supervision from the RAM loss function is still weak. The disentanglement loss may remove source information along with nuisance information, which hinders learning discriminative source clusters.

We address this challenge by designing a progressive curriculum that schedules the strength of the disentanglement constraint. Curriculum learning~\cite{bengio2009curriculum} gradually shifts training from easier to more challenging tasks. Following~\cite{liu2026dual}, early training is driven mainly by the RAM loss function of Eq.~\eqref{eq:riem-aam}, and the
disentanglement constraint is strengthened gradually as training
progresses. The strength of the constraint is controlled by a curriculum weight $\beta(T_{\mathrm{cur}})\in[0,\beta_{\max}]$, a time-varying coefficient of the disentanglement term in Eq.~\eqref{eq:total}, which scales the contribution of the gradient of $\mathcal{L}_{\text{dis}}$ in each parameter update. We use cosine annealing~\cite{loshchilov2017sgdr} in ascending form to increase $\beta$ over training:
\begin{equation}
\beta(T_{\mathrm{cur}})=\beta_{\max}\cdot\frac{1}{2}\!\left(1-\cos\!\left(\frac{T_{\mathrm{cur}}}{T_{\max}}\pi\right)\right),
\label{eq:schedule}
\end{equation}
where $\beta_{\max}$, $T_{\mathrm{cur}}$, and $T_{\max}$ denote the maximum curriculum weight, current epoch, and total number of training epochs, respectively. The schedule in Eq.~\eqref{eq:schedule} shifts training gradually from source discrimination to nuisance disentanglement. Early
in training ($T_{\mathrm{cur}}=0$), $\beta=0$ and
the model learns source discrimination alone through the
RAM loss function. As $T_{\mathrm{cur}}$ approaches $T_{\max}$,
$\beta \rightarrow \beta_{\max}$, progressively
strengthening the sample- and batch-level decorrelation against
the frozen nuisance embedding.

\noindent\textbf{Overall Objective:}
We combine the RAM loss in Eq.~\eqref{eq:riem-aam} with the dual-level disentanglement loss in Eq.~\eqref{eq:dis} under the progressive curriculum schedule in Eq.~\eqref{eq:schedule}. The overall objective, which we term
\textbf{\underline{Cur}}riculum \textbf{\underline{Dis}}entangled
\textbf{\underline{R}}iemannian
\textbf{\underline{A}}dditive-\textbf{\underline{M}}argin softmax
(\textbf{CurDis-RAM}), is defined as
\begin{equation}
\mathcal{L}_{\mathrm{CurDis\text{-}RAM}}
=\mathcal{L}_{\mathrm{RAM}}
+\beta(T_{\mathrm{cur}})\,\underbrace{\big(\mathcal{L}_{\mathrm{sample}}
+\gamma\,\mathcal{L}_{\mathrm{batch}}\big)}_{\mathcal{L}_{\mathrm{dis}}},
\label{eq:total}
\end{equation}
where $\gamma$ is the balancing weight from Eq.~\eqref{eq:dis}. The
first term drives deepfake source discriminability on the Poincar\'e ball,
while the second term, whose influence grows with the curriculum weight
$\beta(T_{\mathrm{cur}})$, suppresses nuisance factor leakage into the
source representation. The optimization of Eq.~\eqref{eq:total}, which
involves both Euclidean and hyperbolic parameters, is described in the next
subsection.
\vspace{-0.20cm}
\subsection{Euclidean and Riemannian Optimization}
\label{subsec:riem_opt}

Our model is trained by minimizing the CurDis-RAM 
objective of Eq.~\eqref{eq:total}, whose parameters lie in both
Euclidean and Riemannian spaces.
Following~\cite{ryohei2020hyperbolic, bdeir2026robust}, we optimize
the two groups of parameters separately. The
Euclidean parameters (the source encoder and linear layers) are
optimized with AdamW~\cite{adamw}.
The hyperbolic parameters, including the class prototypes
$\{\boldsymbol{\mu}_j\}_{j=1}^{K}$, are optimized with Riemannian Adam
(RAdam)~\cite{becigneul2018riemannian}, implemented in the
\texttt{geoopt} library~\cite{kochurov2020geoopt}. RAdam rescales the Euclidean gradient by the inverse of
the metric tensor and keeps every
iterate on the manifold~\cite{nickel2017poincare}. The optimization of hyperbolic parameters can be unstable at low precision~\cite{bdeir2026robust}, so all hyperbolic computations
use \texttt{float64} for numerical stability. We provide detailed training settings in Section~\ref{subsec:Imp}.

\vspace{-0.4cm}
\section{Experimental Setup}
\label{sec:experiments}
\subsection{Datasets}
\noindent\textbf{1) Speaker Factor:} SpoofCeleb~\cite{jung2025spoofceleb} is a large-scale
in-the-wild dataset with over 2.5M utterances from 1,251 speakers.
Its spoofed speech is generated by 23 TTS systems spanning 4 acoustic
models, 6 neural vocoders, and 5 end-to-end systems. We use the
official partition: the training set covers attacks A01--A10
(1,171 speakers) and the evaluation set covers A15--A23 (40 speakers), with no
speaker overlap across partitions.

\noindent\textbf{2) Language Factor:}  MLAAD~v8~\cite{muller2024mlaad} is a multilingual anti-spoofing dataset of synthetic
speech generated by 82 TTS models across 33 architectures in 38 languages. We adopt the source tracing split of~\cite{mullerusing}, which contains 11,100 training, 12,000 development, and 33,900 evaluation utterances.

\begin{table}[t]
\centering
\caption{Proposed speaker-factor and language-factor evaluation
protocols. Each protocol is balanced with a 1:1 ratio of
positive to negative pairs.}
\vspace{-0.2cm}
\label{tab:protocols}
\footnotesize
\setlength{\tabcolsep}{3pt}
\renewcommand{\arraystretch}{1.05}
\begin{tabular}{l c c c c c}
\toprule[1.5pt]
\textbf{\makecell[l]{Eval.\\Protocol}} &
\textbf{\makecell{Source\\Pair}} &
\textbf{\makecell{Factor\\Pair}} &
\textbf{\makecell{\#Total\\Utterances}} &
\textbf{\makecell{\#Positive\\Pairs}} &
\textbf{\makecell{\#Negative\\Pairs}} \\
\midrule[1.5pt]
\multicolumn{6}{c}{\textbf{Speaker Factor}} \\
\midrule
P-I-Spk    & Seen   & Same      & $19{,}298$ & $9{,}649$  & $9{,}649$  \\
P-II-Spk   & Seen   & Different & $20{,}000$ & $10{,}000$ & $10{,}000$ \\
\hdashline
P-III-Spk  & Unseen & Same      & $20{,}000$ & $10{,}000$ & $10{,}000$ \\
P-IV-Spk   & Unseen & Different & $20{,}000$ & $10{,}000$ & $10{,}000$ \\
\bottomrule[1.5pt]
\multicolumn{6}{c}{\textbf{Language Factor}} \\
\midrule
P-I-Lang   & Seen   & Same      & $20{,}000$ & $10{,}000$ & $10{,}000$ \\
P-II-Lang  & Seen   & Different & $20{,}000$ & $10{,}000$ & $10{,}000$ \\
\hdashline
P-III-Lang & Unseen & Same      & $20{,}000$ & $10{,}000$ & $10{,}000$ \\
P-IV-Lang  & Unseen & Different & $20{,}000$ & $10{,}000$ & $10{,}000$ \\
\bottomrule[1.5pt]
\end{tabular}
\end{table}
\vspace{-0.4cm}
\subsection{Proposed Speaker-Factor Evaluation Protocols}
\label{subsec:speaker_protocols}
The official SpoofCeleb protocol, designed for speech deepfake detection and spoofing-robust
speaker verification, does not jointly control source and
speaker factors. Systematic analysis of speaker disentanglement,
however, requires trial pairs in which the two are controlled
independently. We therefore propose four speaker-factor evaluation protocols,
P-I-Spk to P-IV-Spk, which are summarized in
Table~\ref{tab:protocols} and
\textit{publicly released}\footnote{\url{https://huggingface.co/datasets/xxuan-speech/SpoofCeleb_spk_protocal}\label{fn:protocols}} to facilitate
reproducibility. Trials
are categorized by whether source systems are seen or unseen during
training and whether the two utterances share the same speaker
identity. Each protocol is balanced between same-source (positive) and
different-source (negative) pairs. We place particular emphasis on two
hard conditions, \textit{same source, different speaker} and
\textit{different source, same speaker}: the former examines whether
the model can correctly identify utterances as same-source when
speaker identity differs, while the latter probes the degree to which
the model relies on speaker traits rather than source generator cues.

\vspace{-0.1cm}
\begin{table}[!t]
\centering
\caption{Protocol statistics for different languages and language
families. Duration denotes the total audio duration.}
\vspace{-0.2cm}
\label{tab:lang_families}
\setlength{\tabcolsep}{4pt}
\renewcommand{\arraystretch}{1.15}
\begin{tabular}{l l c r r}
\toprule[1.5pt]
\textbf{\makecell[l]{Language\\Family}} & \textbf{Language} &
\textbf{Code} & \textbf{\makecell[r]{\# Total\\Utterances}} &
\textbf{Duration} \\
\midrule[1.5pt]
          & English   & \codeflag{en}{GB} & $48{,}244$  & $100$h $34$m \\
Germanic  & German    & \codeflag{de}{DE} & $16{,}839$  & $35$h $00$m  \\
          & Dutch     & \codeflag{nl}{NL} & $5{,}096$   & $14$h $54$m  \\
\cdashline{2-5}
          & --        & --                & $70{,}179$  & $150$h $28$m \\
\midrule
          & French    & \codeflag{fr}{FR} & $24{,}919$  & $51$h $10$m  \\
Romance   & Italian   & \codeflag{it}{IT} & $20{,}752$  & $37$h $05$m  \\
          & Spanish   & \codeflag{es}{ES} & $14{,}969$  & $26$h $38$m  \\
\cdashline{2-5}
          & --        & --                & $60{,}640$  & $114$h $53$m \\
\midrule
          & Russian   & \codeflag{ru}{RU} & $16{,}054$  & $35$h $59$m  \\
Slavic    & Polish    & \codeflag{pl}{PL} & $22{,}204$  & $48$h $14$m  \\
          & Ukrainian & \codeflag{uk}{UA} & $16{,}741$  & $41$h $23$m  \\
\cdashline{2-5}
          & --        & --                & $54{,}999$  & $125$h $36$m \\
\midrule[1pt]
\textbf{Total} & --   & --                & $\mathbf{185{,}818}$ & \textbf{$\mathbf{390}$h $\mathbf{57}$m} \\
\bottomrule[1.5pt]
\end{tabular}

\end{table}

\vspace{-0.2cm}
\subsection{Proposed Language-Factor Evaluation Protocols}
\label{subsec:lang_protocols}

We analyze the results both by individual language and by the broader language family group. This grouping is motivated by language typology, a subfield of linguistics concerned with studying and categorizing the world’s languages based on their linguistic structural properties~\cite{comrie1988linguistic,toro2025neighbors}. Typological similarity tends to correlate with phylogenetic distance, which borrows the concept of evolutionary trees from biology to measure the historical relatedness and degree of divergence between languages, since languages that have diverged from a common historical ancestor inherited most of their typological features from the ancestor language (see~\cite{ostling2023language} for a discussion on how typological similarity and genealogical relationships interact when analyzing neural embeddings).

We select nine languages representing three language families: Germanic (English, German, Dutch), Romance (French, Italian, Spanish), and Slavic (Russian, Polish, Ukrainian), as summarized in Table~\ref{tab:lang_families}. We choose these languages for two reasons. First, they are among the most represented languages in MLAAD v8~\cite[Table~V]{muller2024mlaad}, providing the largest initial pool of TTS systems per language to construct protocols involving both seen and unseen systems. Second, the three families are distinct branches of the Indo-European family that differ in their phonotactics~\cite{haspelmath2008world}, allowing us to evaluate cross-language transfer of source tracing. 
We propose four language-factor evaluation protocols, P-I-Lang to
P-IV-Lang, whose design aligns with the partitioning methods
in~\cite{xuan25_spsc,marek25_spsc}. Detailed statistics are summarized
in Table~\ref{tab:protocols}, and the protocols are
\textit{publicly released}\footnote{\url{https://huggingface.co/datasets/xxuan-speech/MLAAD_lang_protocal}}
to facilitate reproducibility.

\vspace{-0.3cm}
\subsection{Nuisance Factor Encoders}
\label{subsec:nuisancencoders}
For the speaker factor, we considered three publicly available
embedding extractors: ECAPA-TDNN~\cite{desplanques20_interspeech},
MFA-Conformer~\cite{zhang22h_interspeech}, and
ReDimNet2~\cite{yakovlev26_interspeech}. They were pre-trained on VoxCeleb2 and VoxBlink2, with no speaker overlap
with SpoofCeleb, which is derived from
VoxCeleb1~\cite{jung2025spoofceleb}. For the language factor, we considered the geolocation-aware language
identification model (GeoLID)~\cite{wang2025geolocation} and the
massively multilingual speech language identification model
(MMS-LID)~\cite{pratap2024scaling}. GeoLID is trained on a
157-language multi-domain corpus with geolocation conditioning for
robustness to dialectal and accented variation. MMS-LID is fine-tuned
for 256 languages from a wav2vec~2.0 model pre-trained on more than
1,400 languages. Both cover all 38 languages in MLAAD. The speaker and
language encoders contain approximately 16.0M (ECAPA-TDNN), 22.3M
(MFA-Conformer), 12.3M (ReDimNet2), 1B (GeoLID), and 966M (MMS-LID)
parameters, respectively.\footnote{Links to all pretrained checkpoints
are provided in our code repository.}

\vspace{-0.25cm}

\subsection{Evaluation Metrics}
\label{subsec:metrics}

We report EER, minDCF, and AUC, which assess complementary aspects of source verification performance. Here, minDCF measures scenario-specific decision risk given the decision costs and class priors. The normalized detection cost function (DCF)~\cite{wang2026asvspoof} is
$\mathrm{DCF}(\theta_{\mathrm{th}})=P_{\text{miss}}^{\text{cm}}(\theta_{\mathrm{th}})+\kappa P_{\text{fa}}^{\text{cm}}(\theta_{\mathrm{th}})$, where $\kappa=(C_{\text{fa}}/C_{\text{miss}})\,\pi_{\text{spf}}/(1-\pi_{\text{spf}})$,
$\theta_{\mathrm{th}}$ is the threshold, $\pi_{\text{spf}}$ the spoofing prior, and $C_{\text{miss}}$ and $C_{\text{fa}}$ the miss and false-alarm costs. We use $C_{\text{miss}}=1$, $C_{\text{fa}}=10$, and $\pi_{\text{spf}}=0.5$, and compute $\text{minDCF}=\min_{\theta_{\mathrm{th}}}\mathrm{DCF}(\theta_{\mathrm{th}})$. We report twice the standard deviation across 1{,}000 test-set bootstrap runs~\cite{efron1986bootstrap} (approximately a 95\% confidence interval).

\providecommand{\tabpm}[2]{\mbox{\makebox[2.6em][r]{#1}\makebox[2.1em][l]{\smash{\ensuremath{_{\pm\,#2}}}}}}
\providecommand{\tabavg}[1]{\makebox[2.6em][r]{#1}}
\providecommand{\CDR}{\mbox{CurDis-RAM}}
\providecolor{myblue}{RGB}{232,241,250}
\providecolor{myred}{RGB}{255,235,235}
\providecolor{boxgreen}{RGB}{22,115,82}
\colorlet{mygreen}{boxgreen!6}
\providecolor{headerred}{RGB}{255,77,79}
\newcommand{\StudyRedFrame}[1]{#1}
\newcommand{\StudyProtocolHead}[1]{%
  \StudyRedFrame{%
    \begin{tabular}[c]{@{}*{4}{>{\centering\arraybackslash}m{4.8em}>{\centering\arraybackslash}m{4.5em}>{\centering\arraybackslash}m{3.3em}}@{}}
    \multicolumn{6}{c}{\strut\textbf{Seen Source}} &
    \multicolumn{6}{c}{\strut\textbf{Unseen Source}} \\
    \cmidrule(lr){1-6}\cmidrule(lr){7-12}
    \multicolumn{3}{c}{\strut\textbf{Same #1 (P-I)}} &
    \multicolumn{3}{c}{\strut\textbf{Diff #1 (P-II)}} &
    \multicolumn{3}{c}{\strut\textbf{Same #1 (P-III)}} &
    \multicolumn{3}{c}{\strut\textbf{Diff #1 (P-IV)}} \\
    \cmidrule(lr){1-3}\cmidrule(lr){4-6}
    \cmidrule(lr){7-9}\cmidrule(lr){10-12}
    \textbf{EER(\%)}$\downarrow$ & \textbf{minDCF}$\downarrow$ & \textbf{AUC}$\uparrow$ &
    \textbf{EER(\%)}$\downarrow$ & \textbf{minDCF}$\downarrow$ & \textbf{AUC}$\uparrow$ &
    \textbf{EER(\%)}$\downarrow$ & \textbf{minDCF}$\downarrow$ & \textbf{AUC}$\uparrow$ &
    \textbf{EER(\%)}$\downarrow$ & \textbf{minDCF}$\downarrow$ & \textbf{AUC}$\uparrow$
    \end{tabular}%
  }%
}

\newcommand{\StudyAverageHead}{%
  \begin{tabular}[c]{@{}>{\centering\arraybackslash}m{2.8em}>{\centering\arraybackslash}m{4.5em}>{\centering\arraybackslash}m{3.3em}@{}}
  \multicolumn{3}{c}{\strut\textbf{Average}} \\
  \cmidrule(lr){1-3}
  \multicolumn{3}{c}{\strut\textbf{(All Sets)}} \\
  \cmidrule(lr){1-3}
  \textbf{EER}$\downarrow$ & \textbf{minDCF}$\downarrow$ & \textbf{AUC}$\uparrow$
  \end{tabular}%
}

\newcommand{\StudyTableHead}[1]{%
  \begin{tabular}[c]{@{}l@{}}\textbf{Nuisance}\\\textbf{Encoder}\end{tabular} &
  \begin{tabular}[c]{@{}l@{}}\textbf{Loss}\\\textbf{Function}\end{tabular} &
  \multicolumn{12}{c}{\StudyProtocolHead{#1}} &
  \multicolumn{3}{c}{\StudyAverageHead} &
  $\boldsymbol{\Delta}_{\mathrm{EER}}(\%)$ \\[3pt]
}

\begin{table*}[t]
\centering
\small
\setlength{\tabcolsep}{1.5pt}
\renewcommand{\arraystretch}{1.15}
\caption{Performance of the proposed unified framework with different
nuisance factor encoders and loss functions on (a) the speaker-factor
protocols of SpoofCeleb and (b) the language-factor protocols of MLAAD. The best results are in \textbf{bold}, and the second-best
are \underline{underlined}. Subscripts denote confidence intervals.
$\Delta$ denotes relative improvement compared to the baseline.}
\label{tab:main_encoder_loss}
\vspace{-0.2cm}
\resizebox{\linewidth}{!}{%
\begin{tabular}{@{}>{\raggedright\arraybackslash}m{7.2em}>{\raggedright\arraybackslash}m{5.8em}*{4}{>{\centering\arraybackslash}m{4.8em}>{\centering\arraybackslash}m{4.5em}>{\centering\arraybackslash}m{3.3em}}>{\centering\arraybackslash}m{2.8em}>{\centering\arraybackslash}m{4.5em}>{\centering\arraybackslash}m{3.3em}>{\centering\arraybackslash}m{4.4em}@{}}
\toprule[1.5pt]
\addlinespace[3pt]
\StudyTableHead{Spk}
\midrule
\multicolumn{18}{c}{\textbf{(a) Speaker Factor: SpoofCeleb}} \\
\midrule
\rowcolor{mygreen}
-- & AAM & \tabpm{$0.06$}{0.04} & $0.0019$ & $1.0000$ & \tabpm{$0.09$}{0.04} & $0.0040$ & $1.0000$ & \tabpm{$9.66$}{0.41} & $0.3984$ & $0.8901$ & \tabpm{$10.58$}{0.48} & $0.3994$ & $0.8814$ & \tabavg{$5.10$} & $0.2009$ & $0.9429$ & -- \\
\rowcolor{myblue}
-- & RAM & \tabpm{$0.03$}{0.03} & $0.0005$ & $\underline{0.9999}$ & \tabpm{$0.04$}{0.04} & $0.0007$ & $\underline{0.9998}$ & \tabpm{$7.20$}{0.29} & $0.3754$ & $0.9109$ & \tabpm{$8.19$}{0.39} & $0.3772$ & $0.9001$ & \tabavg{$3.87$} & $0.1885$ & $0.9527$ & $24.18$\% \\
\hdashline
\rowcolor{myblue}
ECAPA-TDNN & \CDR & \tabpm{$\underline{0.01}$}{0.02} & $0.0002$ & $1.0000$ & \tabpm{$\underline{0.01}$}{0.01} & $\underline{0.0001}$ & $1.0000$ & \tabpm{$6.13$}{0.27} & $0.3268$ & $0.9162$ & \tabpm{$7.29$}{0.36} & $0.3613$ & $0.9054$ & \tabavg{$3.36$} & $0.1721$ & $0.9554$ & $34.09$\% \\
\hdashline
\rowcolor{myblue}
MFA-Conformer & \CDR & \tabpm{$\underline{0.01}$}{0.02} & $\underline{0.0001}$ & $\mathbf{1.0000}$ & \tabpm{$\mathbf{0.00}$}{0.00} & $\mathbf{0.0000}$ & $\mathbf{1.0000}$ & \tabpm{$\underline{5.89}$}{0.29} & $\underline{0.2520}$ & $\underline{0.9230}$ & \tabpm{$\underline{7.15}$}{0.35} & $\mathbf{0.3009}$ & $\underline{0.9078}$ & \tabavg{$\underline{3.26}$} & $\mathbf{0.1383}$ & $\underline{0.9577}$ & $\underline{36.00\%}$ \\
\hdashline
\rowcolor{myred}
ReDimNet2 & \CDR
& \tabpm{$\mathbf{0.00}$}{0.00} & $\mathbf{0.0000}$ & $\mathbf{1.0000}$
& \tabpm{$\underline{0.01}$}{0.01} & $0.0002$ & $\mathbf{1.0000}$
& \tabpm{$\mathbf{5.23}$}{0.24} & $\mathbf{0.2508}$ & $\mathbf{0.9296}$
& \tabpm{$\mathbf{6.57}$}{0.32} & $\underline{0.3118}$ & $\mathbf{0.9130}$
& \tabavg{$\mathbf{2.95}$} & $\underline{0.1407}$ & $\mathbf{0.9607}$
& $\mathbf{42.08\%}$ \\
\bottomrule[1.2pt]
\end{tabular}}

\resizebox{\linewidth}{!}{%
\begin{tabular}{@{}>{\raggedright\arraybackslash}m{7.2em}>{\raggedright\arraybackslash}m{5.8em}*{4}{>{\centering\arraybackslash}m{4.8em}>{\centering\arraybackslash}m{4.5em}>{\centering\arraybackslash}m{3.3em}}>{\centering\arraybackslash}m{2.8em}>{\centering\arraybackslash}m{4.5em}>{\centering\arraybackslash}m{3.3em}>{\centering\arraybackslash}m{4.4em}@{}}
\addlinespace[3pt]
\StudyTableHead{Lang}
\midrule
\multicolumn{18}{c}{\textbf{(b) Language Factor: MLAAD}} \\
\midrule
\rowcolor{mygreen}
-- & AAM & \tabpm{$4.69$}{0.22} & $0.2504$ & $0.9789$ & \tabpm{$6.87$}{0.28} & $0.2509$ & $0.9773$ & \tabpm{$15.41$}{0.47} & $0.4768$ & $0.7964$ & \tabpm{$22.31$}{0.48} & $0.4979$ & $0.7187$ & \tabavg{$12.32$} & $0.3690$ & $0.8678$ & -- \\
\rowcolor{myblue}
-- & RAM & \tabpm{$3.68$}{0.20} & $0.2315$ & $0.9882$ & \tabpm{$5.46$}{0.25} & $0.2352$ & $0.9824$ & \tabpm{$8.71$}{0.45} & $0.3911$ & $0.8862$ & \tabpm{$14.23$}{0.47} & $0.4858$ & $0.8089$ & \tabavg{$8.02$} & $0.3359$ & $0.9164$ & $34.90$\% \\
\addlinespace[2pt]
\hdashline
\rowcolor{myblue}
GeoLID & \CDR & \tabpm{$\underline{3.04}$}{0.15} & $\underline{0.2169}$ & $\underline{0.9901}$ & \tabpm{$\underline{5.32}$}{0.24} & $\underline{0.2219}$ & $\underline{0.9839}$ & \tabpm{$\underline{8.65}$}{0.43} & $\underline{0.3856}$ & $\underline{0.8953}$ & \tabpm{$\underline{14.10}$}{0.46} & $\underline{0.4826}$ & $\underline{0.8189}$ & \tabavg{$\underline{7.78}$} & $\underline{0.3268}$ & $\underline{0.9221}$ & $\underline{36.87\%}$ \\
\hdashline
\rowcolor{myred}
MMS-LID & \CDR & \tabpm{$\mathbf{2.91}$}{0.14} & $\mathbf{0.1838}$ & $\mathbf{0.9950}$ & \tabpm{$\mathbf{4.89}$}{0.21} & $\mathbf{0.1959}$ & $\mathbf{0.9891}$ & \tabpm{$\mathbf{6.73}$}{0.43} & $\mathbf{0.3693}$ & $\mathbf{0.9186}$ & \tabpm{$\mathbf{13.89}$}{0.49} & $\mathbf{0.4803}$ & $\mathbf{0.8258}$ & \tabavg{$\mathbf{7.11}$} & $\mathbf{0.3073}$ & $\mathbf{0.9321}$ & $\mathbf{42.33\%}$ \\
\bottomrule[1.5pt]
\end{tabular}}
\vspace{-0.4cm}
\end{table*}

\vspace{-0.25cm}

\subsection{Implementation Details}
\label{subsec:Imp}

We implement our proposed framework using PyTorch Lightning and SpeechBrain libraries, and train all models on a single NVIDIA GH200 Grace Hopper Superchip. Using Librosa, all audio samples are first downsampled to 16~kHz and fixed to 4~s by reflection padding or trimming before extracting features. The acoustic feature extractor opts for lightweight hand-crafted 80-dimensional linear log filterbanks~\cite{xuan2026wavescat}, extracted
using a 25~ms Hanning window with a 10~ms frame shift and a 1024-point FFT. Following~\cite{koutsianos25_interspeech}, we set $s=30$ and $m=0.3$
for the AAM-Softmax of Eq.~\eqref{eq:aam_softmax}. The control
parameters of the proposed RAM and CurDis-RAM loss functions are summarized
in Table~\ref{tab:hyperparams}, and their sensitivity is analyzed in
Section~\ref{sec:sensitivity}.
\vspace{-0.45cm}
\begin{table}[H]
\caption{Control parameters of the proposed RAM and CurDis-RAM loss
functions, selected on the dev sets via grid search.}
\vspace{-0.2cm}
\label{tab:hyperparams}
\centering
\scriptsize
\setlength{\tabcolsep}{3pt}
\renewcommand{\arraystretch}{1.15}
\resizebox{\columnwidth}{!}{%
\begin{tabular}{@{}lcll@{}}
\toprule[1.5pt]
\textbf{Loss Function} & \textbf{Param.} & \textbf{Description} & \textbf{Search Grid}\\
\midrule
RAM & $\boldsymbol{c}$ & curvature & $\{0.1,0.25,0.5,\underline{1},2\}$ \\
(Eq.~\eqref{eq:riem-aam}) & $\boldsymbol{\tau}$ & distance scale factor & $\{1,\underline{2},5,10,20\}$ \\
 & $\boldsymbol{\delta}$ & additive geodesic distance margin & $\{0.025,0.05,\underline{0.1},0.2,0.4\}$ \\
\midrule
CurDis-RAM  & $\boldsymbol{\gamma}$ & dual-level disentanglement weight & $\{0.05,0.1,\underline{0.5},1,2\}$ \\
(Eq.~\eqref{eq:total}) & $\boldsymbol{\beta_{\max}}$ & maximum curriculum weight & $\{0.1,0.25,\underline{0.5},1,2\}$ \\
\bottomrule[1.5pt]
\end{tabular}}
\end{table}
The proposed system is trained with the CurDis-RAM  objective of
Eq.~\eqref{eq:total}. We optimize the hyperbolic prototypes with RAdam and the remaining
parameters with AdamW, using an initial learning rate of $10^{-3}$, which decays by 10\% every epoch. We set the weight decay to $10^{-7}$ to avoid overfitting and perform a linear warmup for the first 2k steps. The batch size is 200.

\section{Experimental Results}
\label{sec:conclusion}
\subsection{Main Experimental Results and Analysis}

To evaluate the effectiveness of the proposed loss functions and the impact of the nuisance factor encoder, Table~\ref{tab:main_encoder_loss} reports the main experimental results, comparing the proposed RAM and CurDis-RAM loss functions against the AAM-Softmax baseline on the eight evaluation protocols. 

First, both losses consistently outperform the baseline AAM loss, regardless of
the nuisance encoder employed. Notably, the ReDimNet2 speaker encoder and MMS-LID language
encoder achieve the best performance. The former owes this advantage to stronger speaker
representation capability, consistent
with~\cite{klein24_interspeech} and~\cite{koutsianos25_interspeech}. The latter may benefit from broader language coverage than GeoLID, yielding stronger language representations. These observations suggest that the better the nuisance encoder on its
designated task (i.e., speaker or language identification), the more effective the disentanglement. The consistent gains across nuisance encoders indicate that the plug-and-play design, which replaces only the frozen nuisance encoder within the whole framework, is flexible and effective.

Second, RAM outperforms the baseline AAM in terms of source tracing performance, even \emph{without} any nuisance encoder, demonstrating the benefits of the hyperbolic embedding space.
Finally, CurDis-RAM paired with the nuisance encoders yields the
best overall results, demonstrating that dual-level 
disentanglement, RAM, progressive
curriculum strategy, and Riemannian optimization work together
effectively.

\vspace{-0.2cm}
\subsection{Analysis Across Languages and Language Families}
\label{sec:lang_analysis}
\begin{figure}[!t]
  \centering
  \includegraphics[width=0.75\columnwidth]{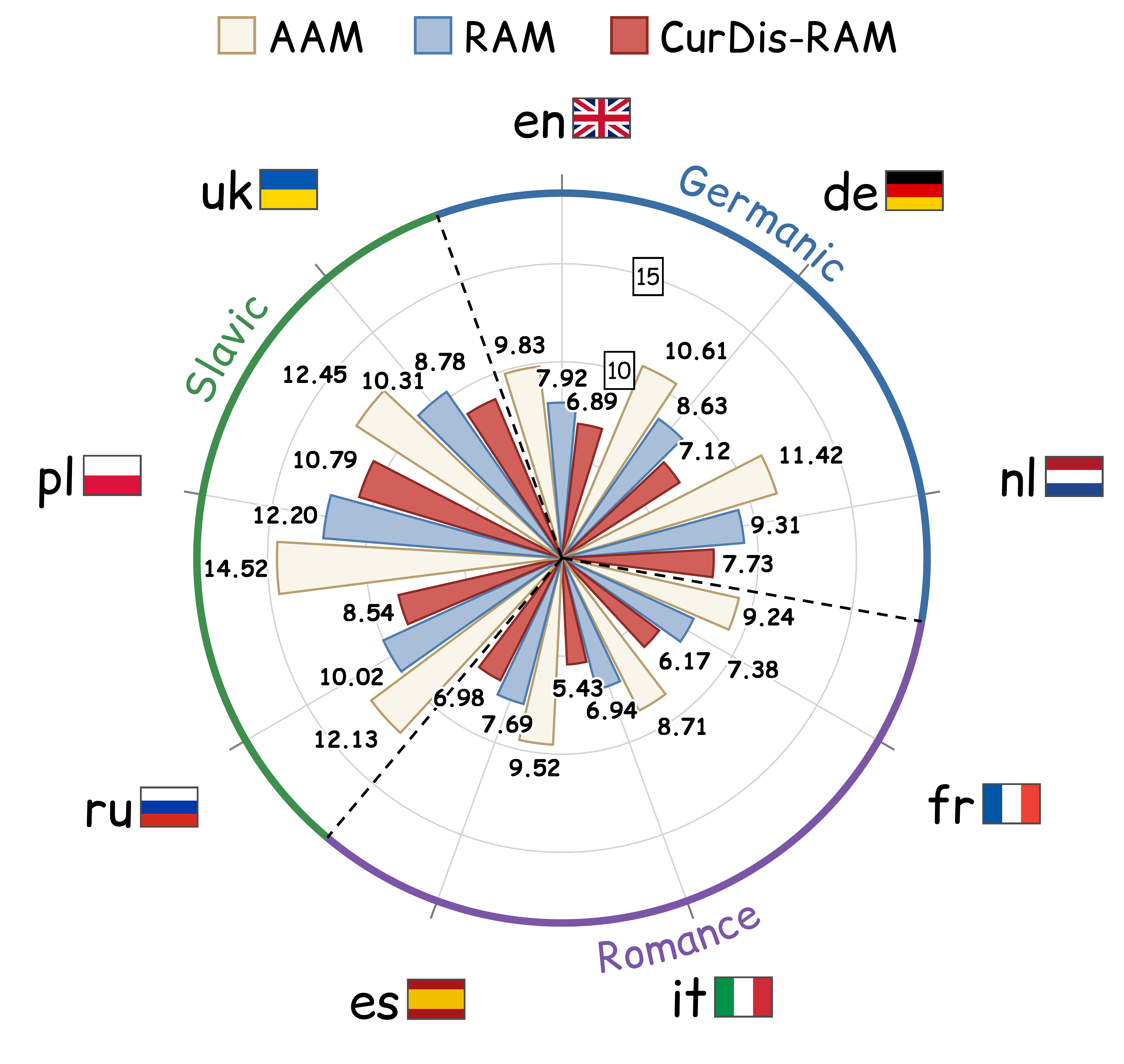}
  \vspace{-0.3cm}
  \caption{The polar bar chart shows the EER (\%) across nine
languages and three language families in the proposed
evaluation sets defined in Table~\ref{tab:lang_families}.}
  \label{fig:lang_rose}
\end{figure}

Fig.~\ref{fig:lang_rose} further compares the performance of the AAM-Softmax, RAM, and CurDis-RAM loss functions within the proposed framework across the nine languages and three language families. The relative order is consistent across all nine languages, with CurDis-RAM performing best, followed by RAM and AAM-Softmax in this order. In particular, CurDis-RAM improves over RAM in every language, which shows the benefit of adding language disentanglement with the progressive curriculum schedule to RAM. Compared with AAM-Softmax, CurDis-RAM yields the largest average gain for the Slavic family and narrows the performance gap between the easiest (Romance) and most difficult (Slavic) families. Within the Slavic family, performance differs between Polish and the East Slavic languages (Russian and Ukrainian), in line with the East--West Slavic split reported in similarity analyses of spoken languages~\cite{toro2025neighbors}.

\vspace{-0.2cm}
\subsection{Ablation Experiments on CurDis-RAM Components}
\label{sec:ablation}
\begin{table}[!h]
\centering
\footnotesize
\caption{Ablation study of CurDis-RAM with the ReDimNet2
(speaker) and MMS-LID (language) nuisance encoders. Results are averaged over P-I-Spk to P-IV-Spk for the speaker factor
and over P-I-Lang to P-IV-Lang for the language factor.}
\label{tab:ablation}
\vspace{-0.2cm}
\setlength{\tabcolsep}{2.5pt}
\renewcommand{\arraystretch}{1.25}
\resizebox{\columnwidth}{!}{%
\begin{tabular}{l cc cc}
\Xhline{1.2pt}
\multirow{2}{*}{System} &
\multicolumn{2}{c}{\textbf{Speaker Factor}} &
\multicolumn{2}{c}{\textbf{Language Factor}} \\
\cline{2-3}\cline{4-5}
 & EER (\%)$\downarrow$ & minDCF$\downarrow$
 & EER (\%)$\downarrow$ & minDCF$\downarrow$ \\
\Xhline{1.2pt}
\rowcolor{myred}
\multicolumn{5}{l}{\textbf{\textit{Proposed Loss Functions}}} \\
\hdashline
\rowcolor{myred}
CurDis-RAM (Overall Objective)
 & $\mathbf{2.96}_{\pm 0.10}$ & $\mathbf{0.1407}$
 & $\mathbf{7.11}_{\pm 0.16}$ & $\mathbf{0.3073}$ \\
\rowcolor{myred}
RAM
 & $3.87_{\pm 0.12}$ & $0.1885$
 & $8.02_{\pm 0.18}$ & $0.3359$ \\
\Xhline{1.0pt}
\rowcolor{mygreen}
\multicolumn{5}{l}{\textbf{\textit{Disentanglement Terms -- Eq.~\eqref{eq:dis}}}} \\
\hdashline
\rowcolor{myblue}
\quad w/o $\mathcal{L}_{\mathrm{sample}}$
 & $3.19_{\pm 0.10}$ & $0.1676$ & $7.34_{\pm 0.17}$ & $0.3177$ \\
\rowcolor{mygreen}
\quad w/o $\mathcal{L}_{\mathrm{batch}}$
 & $3.65_{\pm 0.11}$ & $0.1802$ & $7.78_{\pm 0.18}$ & $0.3275$ \\
\rowcolor{mygreen}
\quad w/ cross-covariance~\cite{liu2026dual}
 & $3.39_{\pm 0.11}$ & $0.1688$ & $7.46_{\pm 0.18}$ & $0.3219$ \\
\Xhline{1.0pt}
\rowcolor{mygreen}
\multicolumn{5}{l}{\textbf{\textit{RAM Loss Function -- Eq.~\eqref{eq:riem-aam}}}} \\
\hdashline
\rowcolor{mygreen}
\quad w/o geodesic margin ($\delta = 0$)
 & $4.50_{\pm 0.12}$ & $0.1923$ & $8.31_{\pm 0.19}$ & $0.3361$ \\
\rowcolor{myblue}
\quad w/o hyperbolic space ($c \to 0$)
 & $4.08_{\pm 0.12}$ & $0.1915$ & $8.19_{\pm 0.18}$ & $0.3348$ \\
\rowcolor{mygreen}
\quad w/ AdamW instead of RAdam
 & $4.94_{\pm 0.13}$ & $0.1982$ & $8.52_{\pm 0.19}$ & $0.3375$ \\
\Xhline{1.0pt}
\rowcolor{mygreen}
\multicolumn{5}{l}{\textbf{\textit{Curriculum Strategy -- Eq.~\eqref{eq:schedule}}}} \\
\hdashline
\rowcolor{myblue}
\quad w/o curriculum ($\beta \equiv \beta_{\max} = 0.5$)
 & $3.92_{\pm 0.12}$ & $0.1911$ & $8.13_{\pm 0.18}$ & $0.3368$ \\
\Xhline{1.2pt}
\end{tabular}
}
\vspace{-0.2cm}
\end{table}

We assess the design choices of the proposed framework with the CurDis-RAM loss function by removing or replacing each choice in controlled variants and measuring the performance impact. Specifically, we consider disentanglement loss terms, geodesic margin, choice of embedding space geometry and optimizer, and curriculum weighting. The ablation results summarized in Table~\ref{tab:ablation} indicate that every variant degrades performance relative to CurDis-RAM, confirming the contribution of each design choice, as analyzed in more detail below.

\noindent\textbf{1) Disentanglement Terms:} Removing one of the two sum terms of
Eq.~\eqref{eq:dis} degrades performance, although both ablated variants still
outperform RAM, indicating that the two terms suppress different forms of dependencies. The degradation is more prominent when the
batch-level term is removed. Replacement of cross-correlation with cross-covariance~\cite{liu2026dual} also degrades performance, confirming the benefit of scale-invariant cross-correlation.

\noindent\textbf{2) RAM Loss Function:} The control parameters in Eq.~\eqref{eq:riem-aam} have the largest
impact on performance. Removing the additive geodesic margin ($\delta = 0$) degrades performance,
as inter-source separability is no longer enlarged. Reducing the hyperbolic
space to its Euclidean limit ($c \to 0$) also degrades performance, as
exponential volume growth is no longer available and closely related
sources become harder to separate. Replacing RAdam with AdamW causes the largest performance drop, exceeding that from removing hyperbolic space. Unlike Riemannian updates, Euclidean AdamW updates are neither rescaled by the inverse metric nor constrained to the manifold, destabilizing prototype learning near the boundary.

\noindent\textbf{3) Curriculum Strategy:} Fixing the disentanglement weight to $\beta_{\max} = 0.5$ (the best choice of $\beta_{\max}$ for CurDis-RAM, as shown in Fig.~\ref{fig:sensitivity}) degrades performance on both factors, confirming the benefit of the progressive schedule. Gradually strengthening the constraint allows the model to learn source discrimination first and then suppress nuisance information.

\vspace{-0.3cm}
\subsection{Control Parameter Sensitivity Experiments}
\label{sec:sensitivity}

\begin{figure*}[!t]
\centering
\includegraphics[width=0.9\textwidth]{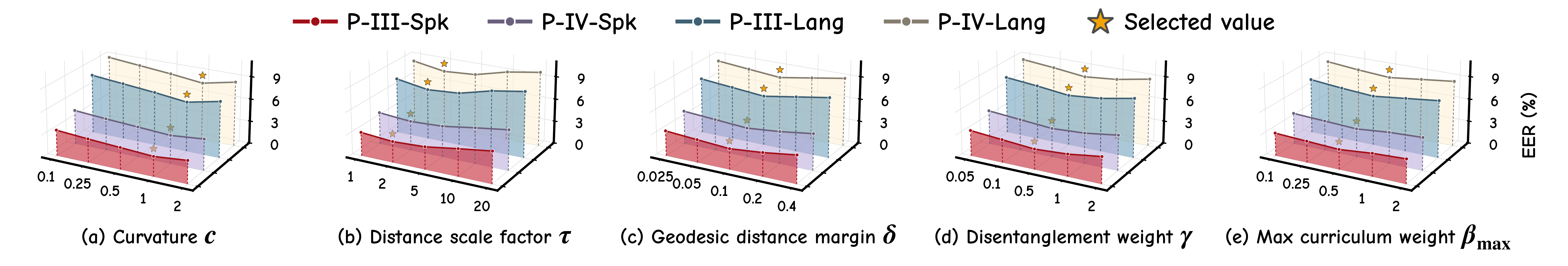}
\vspace{-0.4cm}
\caption{Parameter sensitivity of CurDis-RAM on the unseen-source sets (P-III-Spk, P-IV-Spk, P-III-Lang, and P-IV-Lang), with models selected on dev sets via grid search:
(a)~Curvature $c$, (b)~Distance scale factor $\tau$, (c)~Geodesic distance margin $\delta$, (d)~Disentanglement weight $\gamma$, and (e)~Max curriculum weight $\beta_{\max}$.
Stars mark the selected values, which achieve the lowest EER.}
\label{fig:sensitivity}
\vspace{-0.4cm}
\end{figure*}

The preceding ablation study evaluates the effect of removing or replacing key design choices in the proposed framework with the CurDis-RAM loss function. This section analyzes the sensitivity to the control parameters listed in Table~\ref{tab:hyperparams}, with the results shown in Fig.~\ref{fig:sensitivity}. We observe the following:
{\renewcommand{\labelenumi}{(\alph{enumi})}
\begin{enumerate}
\item For the curvature parameter $c$, performance degrades at relatively small values and improves as $c \rightarrow 1$. This is because small curvatures make the Poincar\'e ball nearly Euclidean, weakening its ability to represent the hierarchical structure of source generators;
\item The distance scale factor $\tau$ controls the sharpness of the geodesic softmax. Extreme values do not support learning discriminative source embeddings: small values flatten the class posteriors and weaken the training gradients, whereas large values over-penalize hard samples and destabilize training;
\item For the geodesic distance margin parameter $\delta$, small margins provide insufficient inter-source separation, and overly large margins over-constrain the geodesic distances between embeddings and prototypes;
\item For the disentanglement weight ($\gamma$) and the maximum curriculum weight ($\beta_{\max}$), the performance degrades when they are set to relatively small values. The reason is that weak disentanglement leaves residual nuisance information in the source embeddings. Overly large values, in turn, let the disentanglement terms dominate the objective, thereby eroding source discriminability;
\item Across all five parameters, the speaker and language factors exhibit consistent trends, and the performance fluctuations remain moderate around the selected values (stars in Fig.~\ref{fig:sensitivity}, underlined in Table~\ref{tab:hyperparams}), indicating robustness to parameter choices.
\end{enumerate}}

\vspace{-0.4cm}
\subsection{Visualization of Speaker- and Language-Factor Invariance}

\begin{figure}[!t]
\centering
\vspace{-0.5cm}
\includegraphics[width=0.83\columnwidth]{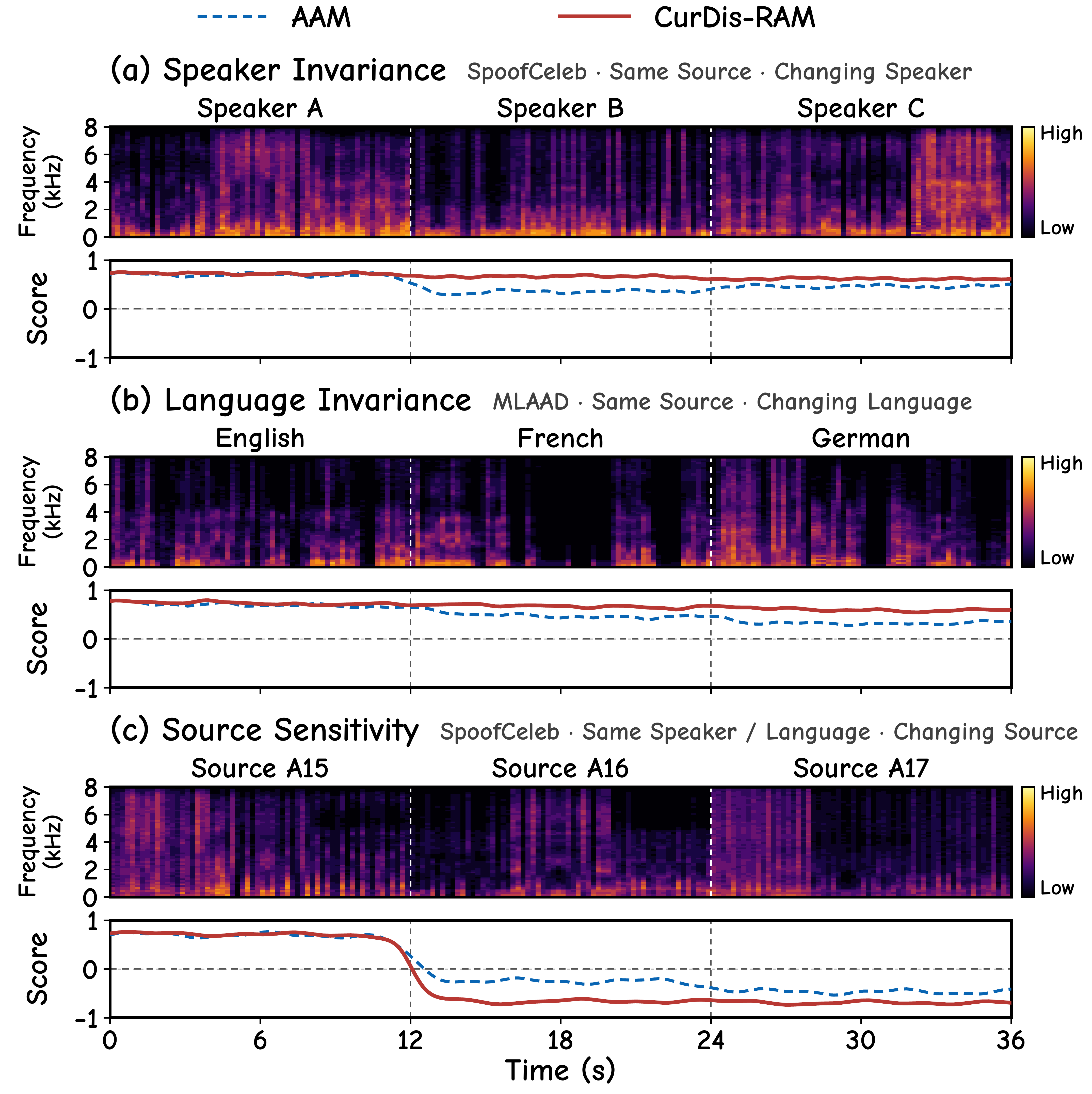}
\vspace{-0.3cm}
\caption{Sliding-window similarity scores under changing speaker (a),
language (b), and source (c). Each panel shows spectrogram (top)
and scores (4~s window, 0.5~s hop) against a reference utterance
from the source of the first segment (bottom), for AAM
(dashed) and CurDis-RAM (solid). The sources are \texttt{MQTTS (A15)} in (a), \texttt{Bark} in (b), and \texttt{MQTTS (A15)} followed by \texttt{VALL-E (A16)} and \texttt{GradTTS with HiFiGAN (A17)} in (c).}
\vspace{-0.4cm}
\label{fig:invariance}
\end{figure}

As our final analysis, Figure~\ref{fig:invariance} compares sliding-window similarity scores for CurDis-RAM and AAM-Softmax to assess nuisance invariance and source discrimination. We concatenate three 12~s segments that share the same source but differ in speaker (Fig.~\ref{fig:invariance}(a)) or language (Fig.~\ref{fig:invariance}(b)), or share the same speaker and language but differ in source (Fig.~\ref{fig:invariance}(c)). Each window embedding is scored against the first segment's embedding. When speaker or language changes, CurDis-RAM scores remain nearly constant, whereas AAM-Softmax scores drop markedly, indicating greater nuisance invariance. When the source changes, both systems produce negative scores, but CurDis-RAM scores are lower, indicating stronger source discrimination.

\vspace{-0.2cm}

\section{Conclusion, Limitations, and Future Work}

We rigorously formulated disentangled speech deepfake source verification and proposed a modular hyperbolic embedding framework for this task. Extensive experiments on two datasets and eight evaluation protocols revealed several important findings, summarized as follows. First, RAM, which shifts modeling from Euclidean to hyperbolic space, substantially improved over AAM-Softmax, the most commonly used loss in source tracing studies. This suggests that hyperbolic embedding space better suits modeling the distribution of deepfake source generators, and that geodesic margins separate them more effectively than angular margins on the hypersphere. Second, adding curriculum-scheduled disentanglement was found to yield further consistent improvements across all nuisance encoders and languages. This suggests that residual speaker and language information acts as a shortcut that limits source verification, consistent with our pilot experiments, and that removing it yields purer, more robust source representations. Consistency across encoders further indicated that the benefit stemmed from disentanglement itself. Importantly, disentanglement was learned entirely at training time, so the nuisance encoder added no test-time complexity, and replacing only this frozen encoder sufficed to switch between speaker and language disentanglement, demonstrating the framework's design flexibility.

Our study has a number of limitations that also suggest promising directions for future work. First, the language protocols covered only three language families (Germanic, Romance, and Slavic), all of which are Indo-European, and extending them to non-Indo-European languages is a natural next step. Second, the disentanglement terms penalized only linear dependencies between source and nuisance embeddings, so they did not guarantee that nuisance information was fully removed. Finally, as a proof of concept, we addressed disentangling the speaker and language factors separately. We did not consider their interaction, which would require a dedicated dataset of both speaker and language variations and source generators. The framework's nuisance encoder is plug-and-play by design and can be extended to other nuisance factors annotated or available in a dataset, such as accent, gender, emotion, speaking style, and recording conditions. The broader long-term challenge is that multiple entangled factors are present simultaneously in the real world, motivating future work on their joint disentanglement.

\section*{Appendix: why auxiliary frozen speaker or language embedding helps}

\label{sec:appendix-auxiliary-embedding-theory-justification}

The proposed hyperbolic embedding framework relies on frozen nuisance encoder $\boldsymbol{\psi}$ as a surrogate of discrete nuisance variable $Z$. Consider the idealized case in which $\boldsymbol{\psi}$ is a \emph{sufficient statistic} for $Z$ given $\mathbf{X}$~\cite{CoverThomas2006,AchilleSoatto2018}:
\begin{equation}
   \label{eq:psi-sufficiency}
Z \perp\!\!\!\perp \mathbf{X} \,\big|\,\boldsymbol{\psi}(\mathbf{X}) 
\end{equation}
or $I(Z;\mathbf{X}) = I(Z;\boldsymbol{\psi}(\mathbf{X}))$, i.e. all $Z$-related information in
$\mathbf{X}$ is retained by $\boldsymbol{\psi}(\mathbf{X})$. This
gives the Markov chain
$Z \to \boldsymbol{\psi}(\mathbf{X}) \to \mathbf{X}
   \to \boldsymbol{\Phi}$, which remains Markov\footnote{Here, \emph{Markov chain} $A \to B \to C$ is used in its information-theoretic sense: $A \perp\!\!\!\perp C \mid B$, i.e., $B$ mediates all dependence between $A$ and $C$.} when
conditioned on $Y$. By the \emph{data-processing
inequality}~\cite{CoverThomas2006},
\begin{equation}
    I\!\left(\boldsymbol{\Phi}; Z \mid Y\right)
    \;\leq\;
    I\!\left(\boldsymbol{\Phi}; \boldsymbol{\psi}(\mathbf{X})
              \mid Y\right).
    \label{eq:psi-dpi-bound}
\end{equation}
Consequently, the following implication holds:
\begin{equation}
    \boldsymbol{\Phi} \perp\!\!\!\perp
        \boldsymbol{\psi}(\mathbf{X}) \,\big|\, Y
    \;\;\Longrightarrow\;\;
    \boldsymbol{\Phi} \perp\!\!\!\perp Z \,\big|\, Y.
    \label{eq:psi-implies-E2}
\end{equation}
That is, enforcing invariance of $\boldsymbol{\Phi}$ to
$\boldsymbol{\psi}(\mathbf{X})$ given $Y$ implies the target invariance~(E2).\footnote{The converse is not true in general. This would additionally require that $\boldsymbol{\psi}(\mathbf{X})$ carries no $Y$-related information beyond what is contained in $Z$ (informally, $\boldsymbol{\psi}\perp\!\!\!\perp Y\mid Z$), which
we do not assume. Hence, enforcing the left-hand side
of~\eqref{eq:psi-implies-E2} is a \emph{sufficient} but not strictly necessary condition for~(E2).} The right-hand side of~\eqref{eq:psi-implies-E2} is~(E2) whereas the left-hand side is expressed entirely in terms of observable embeddings, and therefore admits practical training objective formulations.

This information-theoretic framing motivates two design choices. First, we keep $\boldsymbol{\psi}$ frozen during training, preserving its pretrained role (e.g., speaker identification) as an external reference for defining the nuisance. Second, the closer $\boldsymbol{\psi}$ is to satisfying~\eqref{eq:psi-sufficiency}, the tighter the surrogate. This motivates using a strong, state-of-the-art speaker or language encoder: improved nuisance recognition better approximates~(E2) without requiring changes to source-encoder training.

\bibliographystyle{IEEEtran}
\bibliography{mybib}

\newpage

 




\vfill

\end{document}